# Certified Structural Reliability Theory — Part II: Certification Mechanisms

**Mohsen Rashki**
Department of Architecture Engineering, University of Sistan and Baluchestan, Zahedan, Iran

**Abstract**

Part I of this series develops the theory that determines what a reliability analysis can and cannot claim. It establishes the mathematical foundations for shifting structural reliability analysis from algorithmic efficiency alone to certificate-based analysis. In that analysis, a justified certificate bounds — deterministically or probabilistically — the discrepancy between a computational model and the true performance function. Consequently, a certified reliability analysis generally produces a probability interval rather than a single probability estimate.

Part II translates this theory into practice. It introduces a systematic workflow that converts engineering knowledge into an admissible class of performance functions, derives certificates from available evidence, and establishes (deterministic or probabilistic) guaranteed failure-probability bounds. Six general certification mechanisms are developed to cover a wide range of engineering problems that support a library of certified methods for reliability analysis. We also show how different certification mechanisms can be combined into deterministic, probabilistic, or hybrid schemes, and introduce the concept of anchoring: using evaluated points to constrain the admissible performance functions and thereby reduce the width of deterministic failure-probability bound. In this respect, anchoring plays a role in deterministic certification analogous to that of sampling in probabilistic certification or active learning in surrogate-based reliability analysis. Together, these contributions provide a comprehensive yet extensible framework for reliability analysis with guaranteed failure-probability bounds across engineering domains.

The proposed framework moves reliability analysis beyond reporting a failure-probability estimate by documenting the assumptions, certificates, and epistemic levels that support the resulting bounds. This makes the analysis transparent and open to independent assessment, refinement, and further development by other researchers.

**Keywords:** Imprecise reliability; failure probability; epistemic uncertainty; surrogate modeling; anchoring; finite element.

## 1. Introduction

Classical reliability analysis usually frames failure probability estimation as a problem with a single numerical answer. The analyst chooses a computational model $g_n$ to represent the physical performance function $g^*$, selects from a large and growing family of methods the one that appears appropriate, performs a finite number of evaluations, and reports the outcome as the failure probability. How good that number is depends jointly on the modelling choices, the numerical approximations, the selected method and its tuning parameters. If any one of these is poorly matched to the problem, the result can be wrong, and nothing in the output of the workflow signals it. The word “appropriate”, used above for both the choice of model and the choice of method, deserves a remark of its own. It is itself subjective: it rests on the experience of the practitioner, not on a clear mathematical basis.

In practice the analyst is often well aware of the weak points. The computational model, whether it comes from a surrogate model, finite elements, fluid dynamics or another discretisation, is imperfect. The failure surface may be represented only approximately, as in FORM and SORM. Finite sampling, or an inadequate proposal distribution, may leave parts of the failure region of the model poorly explored, as can happen in Subset Simulation and Importance Sampling. The literature contains many valuable methods that discuss or address these concerns one at a time, but what is missing is a theory that lets a practitioner manage the concerns together, one that states what a given body of evidence can and cannot support, whatever method is used to process it.

Beyond the accuracy of the reported result, a second issue concerns the lasting contribution of individual reliability studies. Considerable research effort is devoted to reporting the safety level of engineered systems, to developing more efficient methods, and to reducing the computational cost of failure-probability estimation. Yet, beyond the reported result and the proposed computational procedure, how much of the knowledge generated by a particular study can be carried forward into subsequent research? Can a reliability analysis contribute more than an individual failure-probability estimate? Can it also leave behind explicit assumptions, verified properties, error bounds, and identified limitations that another researcher can examine and build upon?

This series aims to provide a road map to address these issues. Part I [1] supplies the mathematical foundation and serves as the reference whenever it is unclear what can be claimed. It proves that finite evaluations of the true performance function cannot, by themselves, support a deterministic interval for the failure probability narrower than $[0, 1]$. For an input distribution with a density, and any finite set of exact evaluations, there exist performance functions agreeing with every observation whose failure probabilities lie above $1 - \varepsilon$ and below $\varepsilon$, for every $\varepsilon > 0$. It shows that any claim about a rare event drawn from a few observations must rest on assumptions about the model, the smoothness of the response, the geometry of the failure region or the sampling proposal, and these assumptions are generally silent. The data cannot verify them, and they are often left unstated.

Part I distinguishes *statistical* from *structural* certification. Statistical certification bounds the sampling error of an estimate for a fixed model: given $g_n$ and $N$ samples, how far can the estimate of $P(g_n(X) \leq 0)$ be from its target? Structural certification bounds the discrepancy between the model and the physical response: given what is known about the physics and the numerics, which values of $P(g^*(X) \leq 0)$ are consistent with that knowledge? Both are necessary and neither replaces the other. A narrow confidence interval for the failure probability of the model says nothing about the model error, and a bound on the model error says nothing about sampling error. A complete statement carries both.

We have also shown that a single failure probability value is justified when the performance function is known exactly and the sign of $g^*$ is resolved throughout the input space; in this case, Monte Carlo simulation can estimate the failure probability to a prescribed sampling accuracy, given a sufficient number of function evaluations. When an approximate model is evaluated using finite samples, however, Monte Carlo simulation quantifies only the sampling uncertainty associated with that model, not its discrepancy from the physical system. The result therefore requires a probability bound that accounts for both sources of uncertainty, rather than an uncertified point estimate.

Suppose the evidence about the physical system has been expressed as a pointwise certificate, a function $B$ with

$$| g^*(x) - g_n(x) | \leq B(x) \text{ for every } x.$$

Part I shows that the failure probability then lies in an interval and that the interval is exact:

$$P_f \in [P_c,\ P_c + M_{\mathcal{A}}],\ P_c = P\big(g_n(X) \leq -B(X)\big),\ M_{\mathcal{A}} = P\big(| g_n(X) | \leq B(X)\big),$$

where $P_c$ is the probability of certain failure and the ambiguity mass $M_{\mathcal{A}}$ is the probability on which the evidence cannot decide the sign of $g^*$. The certified interval $[P_c, P_c + M_{\mathcal{A}}]$ is exact for the set of performance functions consistent with the error bound $B$: every value in it is attained by some such function, and among estimators that use only the certificate, the midpoint $P_c + M_{\mathcal{A}}/2$ attains the minimum worst-case error, $M_{\mathcal{A}}/2$ (Part I, Theorems 3.1–3.2). If $M_{\mathcal{A}} > 0$, no single number can be reported as the failure probability, because another function within the same error bound yields a different failure probability. The tightest certificate one can construct is

$$B(x) = \sup_{f} \mid f(x) - g_n(x) \mid,$$

the largest discrepancy over all performance functions $f$ not excluded by the available evidence.

The certificate $B$ is therefore the minimal input for a deterministic guarantee. Guarantees of a different kind, namely probabilistic brackets that contain $P_f$ with a stated confidence over repeated data, can be obtained without a pointwise certificate. They require an explicit sampling premise (independent or exchangeable evaluations of $g^*$ at inputs drawn from $P_X$) and, over any class that admits local modifications of the performance function, a number of evaluations of order $1/\tau$ to reach a bracket of width $\tau$ (Part I, Theorem 4.1 and Section 4.5). Every guarantee therefore rests on something beyond the algorithm: a certificate, or a sampling premise paid for in evaluations.

The foregoing critique does not only impugn random sampling-based algorithms. A related geometric question concerns design-point-based approaches. In standard-normal space, with $U \sim \mathcal{N}(0, I)$ and $G^*(u) = g^*\big(T(u)\big)$, the design-point set is

$$\mathcal{U}^\star = \arg\min_{u:\, G^*(u)=0} \parallel u \parallel.$$

Under the nondegeneracy conditions, finite observations alone do not generally identify $\mathcal{U}^\star$: a smooth perturbation supported away from the data can introduce a closer failure component without changing the available data. Together with Theorem 2.1 of Part I, this shows that finite data alone determine neither the failure probability nor the design point of an otherwise unrestricted performance function.

There is an uncomfortable implication of these conclusions: a reliability method designed only to report a point estimate, even when accompanied by a confidence interval addressing sampling uncertainty, cannot, by mathematical necessity, establish a nontrivial guaranteed bound on the true physical failure probability when it provides neither a verifiable certificate nor an explicit probabilistic bound on model discrepancy (regardless of whether it is Monte Carlo simulation, Subset Simulation, FORM, SORM, line sampling, Kriging-based reliability analysis, or any other reliability method.). On many practical problems the model discrepancy may be small and the reported number may be a useful estimate; the point is that such a method has no means of distinguishing those problems from the ones on which the discrepancy is large. Thus, replacing unsupported point estimates with mathematically justified probability bounds is necessary, not optional, whenever a guaranteed reliability result is sought. Point estimates may still be useful, but without a verifiable certificate or an explicit probabilistic premise, their correctness and accuracy cannot be mathematically guaranteed from the available evidence. Any claim of efficiency and accuracy under these conditions is therefore mathematically untenable.

Part II develops a systematic framework for translating the mathematical foundation of Part I into practical certified reliability methods. Its central objective is to show how engineering knowledge can be formalized and used to establish justified error bounds, ultimately yielding guaranteed intervals for the true failure probability. The principal outcome is an extensible library of certification approaches. The library is not intended to be exhaustive; it provides a foundation that researchers can assess, refine, and extend as new forms of engineering knowledge and certification techniques become available.

The framework is developed in four main stages. Section 2 introduces an approach which organizes the available physical, mathematical, numerical, and statistical evidence and determines the assumptions under which it can support a certificate. Section 3 presents six general certification mechanisms: approximation-based, residual/stability-based, monotonicity-based, energy-principle-based, scenario-based, and conformal. The first four establish deterministic pointwise bounds, whereas the latter two provide probabilistic coverage guarantees. The section also examines how compatible certificates can be composed and how deterministic and probabilistic certification can be combined over disjoint regions of the input space.

Section 4 presents practical constructions of these mechanisms for representative engineering modelling problems, showing how their required information is obtained, how their validity is established, and how the resulting certificates produce reliability intervals. Throughout, the assumptions, scope, and limitations of each approach are made explicit, providing a basis for independent assessment and further development. Section 5 illustrates the framework on an axial bar.

## 2. The knowledge-to-certificate chain

In current reliability practice, even a seemingly simple problem can yield misleading results when solved with an unsuitable method. A method chosen without justification—driven by habit, convention, or unexamined judgment—may produce a point estimate with a small confidence interval that appears precise but lies far from the true failure probability. But how can we mathematically represent this fact? And how can we choose a proper algorithm for a given reliability problem? This section answers these questions by establishing a logical chain from engineering knowledge to guaranteed intervals—the chain that the Epistemic Class Builder (ECB) operationalizes. The following definitions establish these concepts in precise mathematical terms.

### 2.1 The admissible class of functions

The true performance function typically exhibits structural properties arising from physical principles: equilibrium equations, constitutive bounds, monotonicity, convexity, or physical envelopes. A central message of this study is that the guarantee/efficiency in reliability analysis do not originate from the sophistication of an algorithm, it originates from the knowledge we possess about the true performance function $g^*$. The algorithm merely propagates that knowledge through the computational framework.

The exact specification of $g^*$ is often unattainable. We therefore define the admissible class $\mathcal{G}$ as the set of all functions compatible with our engineering knowledge about the reliability problem at hand. The true function $g^*$ belongs to this class, provided that the knowledge is correct.

Let $\mathcal{C}$ be a collection of mathematical constraints derived from engineering knowledge about a problem—for example, bounded derivatives, physical envelopes, or monotonicity. The admissible class is defined as:

$$\mathcal{G} = \{f: \mathbb{R}^d \rightarrow \mathbb{R} \mid f \text{ satisfies all constraints in } \mathcal{C}\}.$$

By construction, provided the constraints are correct and consistent, the true performance function satisfies $g^* \in \mathcal{G}$. Constraints are, in general, established only on a certification domain $\mathcal{D}$. Outside $\mathcal{D}$ the function class is unrestricted, so $B = +\infty$ there and $M_A \geq P(X \notin \mathcal{D})$.

Each distinct piece of engineering knowledge imposes a specific constraint $\mathcal{C}_i$—for instance, "the function is $s$-times differentiable" or "the function lies between physical bounds $g^-$ and $g^+$." This induces an elementary admissible class:

$$\mathcal{G}_i = \{f: f \text{ obeys constraint } \mathcal{C}_i\}.$$

When multiple independent, justified pieces of knowledge are available, the true function must obey all of them simultaneously. We combine these elementary classes by intersection:

$$\mathcal{G} = \bigcap\nolimits_{i=1}^{m} \mathcal{G}_i.$$

For example, suppose the true performance function $g^*$ is known to be:

1. $s$-times differentiable with bounded derivatives,
2. Physically bounded between $g^-$ and $g^+$,
3. Matching observed training data $(x_i, y_i)$.

The admissible class then takes the mathematical form:

$$\mathcal{G} = \mathcal{G}_{\text{smooth}} \cap \mathcal{G}_{\text{phys}} \cap \mathcal{G}_{\text{data}} = \{f: \| D^s f \|_\infty \leq L_s, g^- \leq f \leq g^+, f(x_i) = y_i\}.$$

## 2.2 The bridge between knowledge and models

The admissible class $\mathcal{G}$ defined in the previous subsection represents the set of functions consistent with physical knowledge, with $g^* \in \mathcal{G}$. The surrogate (or the reliability method) $g_n$, in contrast, is typically chosen by the practitioner based on computational convenience. The following theorem establishes the bridge between these two objects.

**Theorem 2.1.** Let $\mathcal{G}$ be an admissible class with $g^* \in \mathcal{G}$, and let $g_n$ be any function. Define

$$B(x) = \sup\nolimits_{f \in \mathcal{G}} | f(x) - g_n(x) |.$$

Then:

$$| g^*(x) - g_n(x) | \leq B(x) \; \forall x.$$

**Proof.** Since $g^* \in \mathcal{G}$, it is among the functions over which the supremum is taken. Hence:

$$| g^*(x) - g_n(x) | \leq \sup\nolimits_{f \in \mathcal{G}} | f(x) - g_n(x) | = B(x).$$

This certificate remains valid even when $g_n \notin \mathcal{G}$. A surrogate outside $\mathcal{G}$ yields a valid but potentially loose certificate. For a fixed $g_n$, the certificate $B(x) = \sup_{f \in \mathcal{G}} | f(x) - g_n(x) |$ is the pointwise tightest possible bound: any $B'(x) \geq | f(x) - g_n(x) |$ for all $f \in \mathcal{G}$ satisfies $B'(x) \geq B(x)$. The surrogate that minimizes $B(x)$ (equivalently, the one centered at the midpoint of the pointwise range $V(x) = \{f(x): f \in \mathcal{G}\}$) yields the narrowest certified interval.

This approach opens the door to answering the questions posed at the start of this section. The admissible class $\mathcal{G}$ provides the encoding—a formal container for everything we know about $g^*$. Theorem 2.1 then shows how this encoding yields a certificate $B(x)$, which in turn produces a guaranteed interval. Unlike classical reliability analysis, where an unsuitable method can produce a number that is silently wrong, certified reliability analysis preserves validity under any choice of surrogate or mechanism. A poor choice yields an interval that is valid but uninformative — wider than necessary, yet still guaranteed to contain the true failure probability. The certification guarantees correctness; only the resolution of the result is affected by the choice. The theorem also illuminates the second question: how to choose an appropriate method. For a given admissible class $\mathcal{G}$, the preferred surrogate $g_n$ is the one that provides narrowest certified interval.

This framework also clarifies a common confusion in the reliability literature. When researchers compare methods, they may compare tools designed for fundamentally different admissible classes. A fair comparison is therefore only possible if the admissible class $\mathcal{G}$ is explicitly stated. Without this specification, the question of which method is "better" has no well-defined meaning.

**Remark 2.1.** The guarantee $g^* \in \mathcal{G}$ depends on the correctness of every rule in $\mathcal{C}$. If any rule is incorrect, the certificate $B(x)$ may fail to bound $g^*$, and the certified interval becomes invalid. Here, since $\mathcal{C}$ is explicitly documented, every assumption is auditable. A reviewer, regulator, or engineer can examine each rule, verify its justification, and assess its appropriateness for the problem. If a rule is found to be unjustified, it can be refined or replaced.

## 2.3 Epistemic levels of certification

A certified reliability statement is as reliable as the knowledge from which the admissible class $\mathcal{G}$ and the certificate $B$ are built. We therefore treat each piece of knowledge as an explicit item of the form “the target function $g^*$ satisfies constraint $\mathcal{C}$”, assess how the item is justified, and report the assessments together with the result.

Three kinds of items can constrain $\mathcal{G}$: structural rules (e.g., a derivative bound, a Lipschitz constant, a stability constant, monotonicity); data statements (the evaluations of $g^*$ are exact, or their error is enclosed); and computed inputs (gradients, residual norms, design points). As presented in Table 1, the epistemic level of an item describes how its statement is justified. Levels T, V and C apply to deterministic statements and distinguish proof, rigorous verification and unverified assumption. Level S applies to guarantees that hold with a stated probability over a specified random experiment, such as a calibration sample, and its premise depends on the method. For split-conformal calibration, the calibration inputs must be drawn independently from the input distribution, without adaptive sampling or distribution shift, and independently of everything used to construct or select the surrogate. For other statistical guarantees the corresponding conditions must be stated; for scenario optimisation these include structural conditions such as convexity of the program and a valid bound on the support dimension. In every case each element of the premise is itself justified at one of the levels T, V or C.

Although Table 1 lists the levels in sequence, Level S is deliberately not ranked against Level C. Levels T, V and C describe how a deterministic statement is justified (T strongest, C weakest), whereas S is a different type of guarantee, and a coverage statement whose premise is satisfied may be more reliable than an unchecked assumption. A result is characterized by the weakest of the T, V and C levels among its deterministic items. If any S item is used, the result is also reported as probabilistic, together with the method, the probability with which the guarantee holds, whether it holds with high confidence or only on average over repeated analyses, and the level at which its premise is justified; the statistical guarantee is conditional on the deterministic items entering the same enclosure. For example, a proven bound (T), a validated estimate (V) and an assumed bound (C) give a deterministic part of Level C; adding a conformal calibration holding with confidence 0.999 at miscoverage 0.01, with a premise justified at Level T, makes the result probabilistic and conditional on the assumed bound. This characterization is a reporting convention and it is never a probability that an item is true, so the full list of levels is always reported.

Table 2 gives representative examples of items and their levels and, Fig 1 summarizes the entire explained process as a chain.

Table 1. Epistemic levels of knowledge items.

| Level $\mathcal{L}$ | Justification | Admissible evidence |
| --- | --- | --- |
| **T** (Theoretical) | Proven analytically. | A proof from the governing equations or from the closed form of $g^*$, including every constant (for example, a third-derivative bound of an explicit $g^*$; monotonicity proven from the governing equations). |
| **V** (Verified) | Established by a rigorous computation. | Interval arithmetic or another validated enclosure, or a guaranteed a posteriori estimator, covered by a stated rigorous bound; a small residual or a conditioning heuristic does not qualify (for example, a derivative bound by interval arithmetic; a discretisation error enclosed by a guaranteed estimator). |
| **C** (Assumed from experience) | Adopted without formal validation. | Engineering judgment; a bound stated in a code or its background document (a code safety factor on loads or resistances does not qualify by itself); a computed input whose accuracy is not verified (an unenclosed grid maximum, an unverified optimiser output). |
| **S** (Statistical) | A guarantee over a stated random experiment. | A coverage or violation-probability guarantee from split-conformal calibration, scenario optimisation or stratified validation, whose method-specific premise is satisfied. |

Table 2. Examples of items and their epistemic levels.

| Item | Level T | Level V | Level C |
| --- | --- | --- | --- |
| L*th*-derivative bound L*th* | Closed-form $g^*$ | Interval arithmetic or validated differentiation over the domain | Assumed from experience |
| Anchor data (gradient, Hessian, design-point value) | Solved in closed form, Obtained from convex function | Enclosed by a validated procedure | finite differences; Optimizer output with a tolerance |
| Residual norm over the domain | Analytic | Enclosed over the whole domain | Collocation points or plain quadrature |
| Exactness of the evaluations | Closed-form $g^*$ | Discretisation and solver error enclosed | Numerical solver treated as exact |
| Monotonicity | Proven from the governing equations | Rarely available | Assumed from experience |

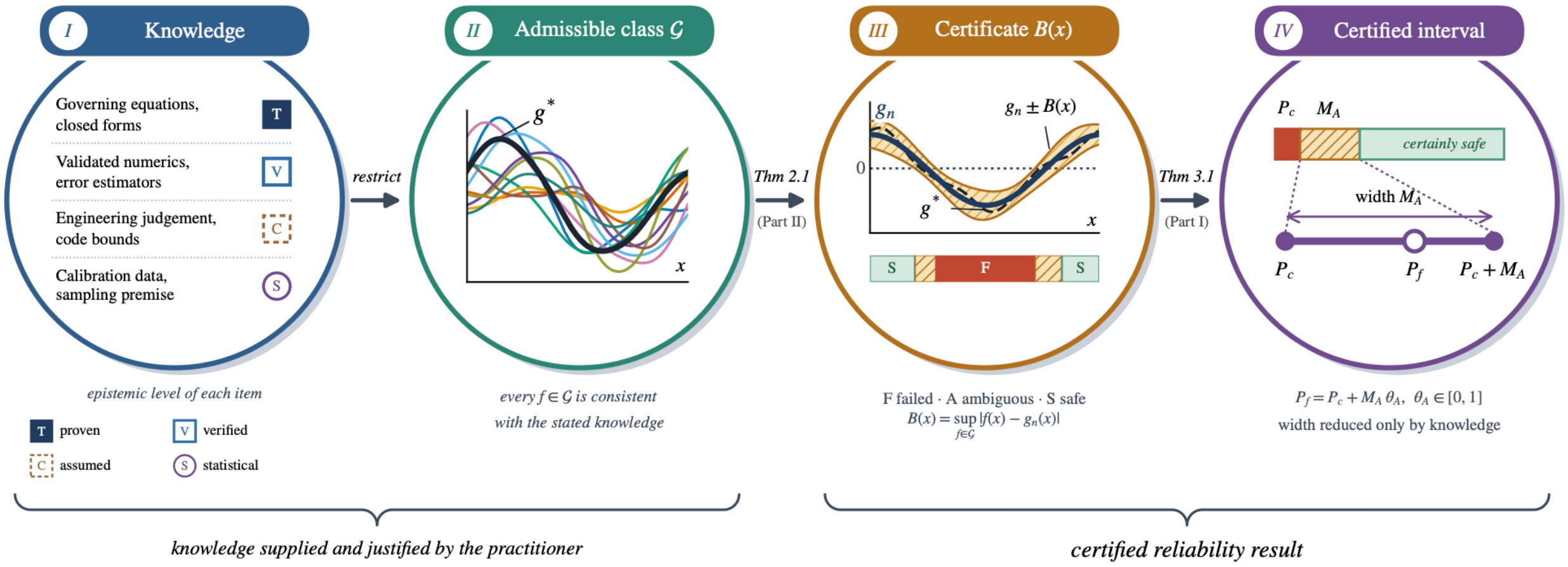

Fig 1. The certified reliability chain. Each knowledge item, with its epistemic level, restricts the admissible class $\mathcal{G}$; the induced pointwise certificate $B(x)$ partitions the input space into certainly failed ($F$), ambiguous ($A$) and certainly safe ($S$) regions; the attainable-set theorem converts their probability masses into the interval containing $P_f$.

**Remark 2.2.** In abstract form, $B$ is a single function. In engineering practice, it is bounded by the sum of contributions from distinct sources of discrepancy: model-form error between the physical system and the mathematical model, discretization error between the model and its numerical solution, solver and algebraic error between the numerical solution and its computed realization, surrogate error between the numerical solution and any learned or reduced approximation, and quadrature or reconstruction error from postprocessing.

## 2.4 Information monotonicity

We now formalize the intuition that more knowledge shrinks uncertainty. Shrinking the admissible class tightens the certificate and narrows the guaranteed interval. Conversely, ignorance widens the interval—in the limiting case where $\mathcal{G}$ contains all functions, the interval widens to the full unit interval $[0, 1]$.

This monotonic relationship quantifies how each constraint reduces ambiguity and underscores a central message of this work: efficiency and guarantee come from the practitioner's knowledge, not from the algorithm.

**Theorem 2.2.** Let $\mathcal{G}_1 \subseteq \mathcal{G}_2$ be two admissible classes. Define

$$B_i(x) = \sup_{f \in \mathcal{G}_i} | f(x) - g_n(x) |.$$

Then:

1. $B_1(x) \leq B_2(x)$ for all $x$.
2. $M_{\mathcal{A}}(\mathcal{G}_1) \leq M_{\mathcal{A}}(\mathcal{G}_2)$.
3. The certified interval under $\mathcal{G}_1$ is no wider than that under $\mathcal{G}_2$.

**Proof.** We have $P_c(B_1) = \mathbb{P}(g_n \leq -B_1)$ and $P_c(B_2) = \mathbb{P}(g_n \leq -B_2)$. Since $B_1 \leq B_2$, $-B_1 \geq -B_2$, so $\{g_n \leq -B_1\} \supseteq \{g_n \leq -B_2\}$, therefore $P_c(B_1) \geq P_c(B_2)$ and:

$$P_c(B_1) + M_{\mathcal{A}}(B_1) = \mathbb{P}(g_n \leq B_1) \leq \mathbb{P}(g_n \leq B_2) = P_c(B_2) + M_{\mathcal{A}}(B_2)$$

Consequently, we obtain:

$$[P_c(B_1), P_c(B_1) + M_{\mathcal{A}}(B_1)] \subseteq [P_c(B_2), P_c(B_2) + M_{\mathcal{A}}(B_2)]$$

This theorem echoes the No-Free-Lunch philosophy that states without structural assumptions encoded in $\mathcal{G}$, no non-trivial guaranteed bound is possible.

In particular, for the class of all continuous functions that match finitely many exact observations, $B(x) = +\infty$ off the data points, so $P_c = 0$, $M_{\mathcal{A}} = 1$ and the interval is [0, 1]. This is the Finite-Data Impossibility Theorem of Part I (Theorem 2.1).

The result can be expressed as a chain:

More knowledge $\rightarrow$ Smaller $\mathcal{G}$ $\rightarrow$ Smaller $B(x)$ $\rightarrow$ Smaller $M_{\mathcal{A}}$ $\rightarrow$ Tighter $[P_c,\ P_c + M_{\mathcal{A}}]$

In Section 3.4, this case is discussed and illustrated with solved examples.

The proposed chain redefines what a reliability analysis should produce. While the traditional output is a point estimate of the failure probability, the certified output is an interval $[P_c,\ P_c + M_{\mathcal{A}}]$ together with the admissible class $\mathcal{G}$ itself. When a practitioner or researcher reports a certified interval, they must also report what they obtained/assumed about $g^*$ (e.g., smoothness, bounding assumptions, polynomial degree, validation approach, and so on). These assumptions become part of the scientific record. Future researchers studying similar problems can inherit these constraints, enriching $\mathcal{G}$ without re-validating from scratch. Over time, the admissible class for a given problem type becomes richer, the certificate tighter, and the guarantee stronger.

## 3. Mechanisms of certification

This section describes the practitioner's role in the certified reliability paradigm and presents some general mechanisms by which physical, numerical, and statistical knowledge can be converted into either deterministic or probabilistic certificates. The section then addresses two operations that extend the individual mechanisms: the composition of multiple certificates, where enclosures from different mechanisms are intersected over the same input domain or combined over disjoint regions; and the refinement of an admissible class by anchoring, where additional function evaluations; from any procedure, whatever its own probability estimate; are retained as pointwise constraints on the independently justified class.

### 3.1 The shifting responsibility of the practitioner

Certified reliability redefines what an engineer is responsible for when they report a failure probability.

In the classical framing, the practitioner's expertise is generally directed toward statistical knowledge: learning and selecting a reliability method among the thousands that continue to be developed, tuning its algorithmic parameters, deciding when to stop search process, sampling or when the surrogate is accurate enough, and finally reporting a failure probability, while silent structural assumptions often determine what that failure probability actually is. Validation in this paradigm is retrospective, in that a paper/study reports agreement with Monte Carlo on a handful of benchmark problems and offers that agreement as evidence that the method will agree on the next problem. Agreement on benchmarks selected by the authors demonstrates performance on those examples; it does not, by itself, establish a guarantee for an unexamined physical response. Heuristic parameter tuning compounds the difficulty, because the reported agreement is contingent on a particular parameter choice, and even a modest change in that choice can leave previously solved validation problems unsolved, or solved to visibly different accuracy, so that the agreement obtained under one setting is not necessarily reproduced under another.

Certified reliability redirects the practitioner's expertise toward the curation and formalization of evidence. The primary intellectual act is no longer the selection of a classical algorithm; it is the construction of the certificate $B(x)$ — the explicit deposit of everything the practitioner knows about the physical system: conservation laws, monotonicity, convexity, and other structural properties; numerical verification evidence such as mesh-convergence studies, discretization-error estimates, and rounding-error enclosures; and empirical validation data such as experimental bounds, calibration tests, and field measurements. The certificate is the moment at which that knowledge is written down in a form that can be checked, propagated through the reliability framework, and reproduced by a third party. Unlike a reported failure probability in the classical framing, it is a public object. A third party can inspect not only the bound but also every knowledge item on which it rests and the level assigned to each (Section 2.3), and can contest any item independently of the number the analysis produces.

Once the admissible class $\mathcal{G}$ has been established following the protocol of Section 2, the practitioner's remaining task is to identify a surrogate that is fit to the knowledge they actually hold. Two routes are available, and they are not exclusive:

a) Library route: identify the certified surrogate in the library of Section 4 whose admissible class matches the problem's knowledge structure, and adopt it.

b) Custom route: construct the certificate $B(x)$ for the specific problem using the certification mechanisms of Section 3.2 — either because no library entry matches the knowledge structure at hand, or because a problem-specific certificate is tighter than the generic one.

The library route lowers the expertise threshold, since the practitioner need not be an expert in every method or mechanism, and the Custom route adapts the certificate to the problem's specific evidence.

This approach therefore redefines the impact of reliability research: the most valuable contributions are those that systematically explore specific engineering domains, reveal their underlying physical and numerical structure, and derive provable or conservatively assumed certificates $B(x)$. A researcher who provides a $B(x)$ or a certified admissible class $\mathcal{G}$ for a domain has provided a reusable guarantee, valid within the specified physical domain, parameter range, boundary conditions, model assumptions, and numerical implementation. Reliability analysis by this approach then is not just solving a probabilistic integral and reporting a number; it has established a certified framework for that domain.

## 3.2 Mechanisms to construct certificates

The mechanisms developed in this series cover the knowledge structures employed by the certified approaches of Section 4. This classification reflects the authors' current understanding of the field and is not claimed to be exhaustive. Because the framework of Part I is agnostic to how the pointwise certificate $B(x)$ is constructed, additional computability structures can be incorporated without modification to the theory; researchers may develop further mechanisms as new forms of justified evidence become available.

The mechanisms are presented as six, on the criterion that each identifies a distinct way in which available knowledge is rendered computable as a certificate. They fall into two families according to the type of guarantee they provide: Four deterministic pointwise mechanisms (approximation-based, residual/stability, monotone-function, and energy-principle), and two probabilistic coverage mechanisms (scenario-based and conformal).

A deterministic certificate $(L, U, \mathcal{G}, \mathcal{L})$ consists of an enclosure $L(x) \leq g^*(x) \leq U(x)$, the admissible class $\mathcal{G}$ from which it is derived ($g^* \in \mathcal{G}$), and the list $\mathcal{L}$ of knowledge items with their levels $T, V$ or $C$. The interval partitions the input space into three regions: *certainly failed*, $U(x) \leq 0$; *certainly safe*, $L(x) > 0$; and *ambiguous*, the remainder, in which the interval straddles zero and the sign of $g^*(x)$ is undetermined. With $P_c = P_X(U \leq 0)$ and the ambiguity mass $M_{\mathcal{A}} = P_X(L \leq 0 < U)$, $P_c \leq P_f \leq P_c + M_{\mathcal{A}}$. Both probabilities are computed by ordinary Monte Carlo on the cheap model and the certificate, with no further evaluation of $g^*$. When the certificate is presented by a surrogate $g_n$ with half-width $B$, so that $L = g_n - B$ and $U = g_n + B$, the three regions are $g_n \leq -B$, $g_n > B$, and the intervening band. Here, a certificate is valid only within its *certification domain* $D$, the part of the input space in which its assumptions have been verified; outside $D$, $L = -\infty$ and $U = +\infty$, so the mass outside $D$ is ambiguous.

### 3.2.1 Approximation-based certification

This mechanism applies whenever a provable bound on the smoothness or complexity of the true performance function can be established. Such a bound defines a class of functions to which $g^*$ is known to belong, together with a single number $M$ that limits how complex any member of the class may be (e.g., a bound on a derivative, on the rate of variation, or on the total weight of a basis representation, depending on the class).

The admissible class is

$$\mathcal{G} = \{g: \text{complexity}(g) \leq M, g \text{ satisfies the anchoring information } J\},$$

where $J$ may contain exact or interval-valued information on values, gradients, Hessians, or interpolation data at known points: for each item $j \in J$, $g$ must agree with the exact observation or satisfy the corresponding enclosure. The knowledge input is the triple

$$(M, J, \text{approximation construction}),$$

in which $M$ limits the complexity of the true response, $J$ supplies the available anchoring information, and the approximation construction (a Taylor expansion, a kernel interpolant, a basis projection) provides the error formula $\eta_n(x)$ and the resulting certificate

$$B_n(x; M; J), \ \mid g^*(x) - g_n(x) \mid \leq B_n(x; M; J) \ \forall x.$$

The certificate is the mechanism's output; $M$ and $J$ are its inputs and must be justified independently, not inferred from the approximation itself.

In case of SORM as a second-order Taylor certificate, let $x^* \in D$ be any expansion point (it was design point in Part I), $h = x - x^*$, and let $g_n$ be the second-order Taylor expansion of $g^*$ at $x^*$. Suppose $g^*$ is three-times continuously differentiable on $D$, the segment $[x^*, x]$ lies in $D$, and

$$\sup_{z \in D} \sup_{\|v\|=1} |D^3 g^*(z)[v, v, v]| \leq L_3,$$

a bound on the third directional derivative uniform over all unit directions and all points of the certification domain. The Lagrange remainder gives

$$g^*(x) - g_n(x) = \frac{1}{6} D^3 g^*(\xi)[h, h, h], \ \xi \in [x^*, x],$$

and hence, following this mechanism, we obtain

$$B_{\text{SORM}}(x) = L_3 \frac{\|x - x^*\|^3}{6}.$$

The bound is valid around any selected expansion point; identification of $x^*$ as the design point affects the conventional FORM/SORM interpretation and the quality of the approximation, not the validity of the inequality.

In practice the value, gradient, and Hessian at $x^*$ may themselves be computed numerically. Let

$$\mid g^*(x^*) - \hat{g}(x^*) \mid \leq \hat{r},$$

$$\| \nabla g^*(x^*) - \widehat{\nabla g}(x^*) \|_2 \leq \hat{\delta},$$

$$\| \nabla^2 g^*(x^*) - \widehat{\nabla^2 g}(x^*) \|_2 \leq \widehat{\Delta},$$

where the last norm is the matrix spectral norm, and construct $g_n$ from $\hat{g}(x^*)$, $\widehat{\nabla g}(x^*)$, $\widehat{\nabla^2 g}(x^*)$. Then

$$B(x) = \hat{r} + \hat{\delta} \| h \| + \frac{1}{2} \widehat{\Delta} \| h \|^2 + \frac{1}{6} L_3 \| h \|^3,$$

and $\mid g^*(x) - g_n(x) \mid \leq B(x)$. The quantities $\hat{r}, \hat{\delta}, \widehat{\Delta}$ must be validated error enclosures, not numerical residuals or estimates of solver accuracy.

As discussed at the end of this section, adding valid observations shrinks the admissible class, $\mathcal{G}_{n+1} \subseteq \mathcal{G}_n$, provided the new constraints are consistent with the original complexity bound and assumptions. Consequently

$$\inf_{g \in \mathcal{G}_{n+1}} g(x) \geq \inf_{g \in \mathcal{G}_n} g(x), \ \sup_{g \in \mathcal{G}_{n+1}} g(x) \leq \sup_{g \in \mathcal{G}_n} g(x),$$

so the exact pointwise range cannot widen. In Section 4 we show how certification can be derived from the RKHS/Kriging [2], [3], [4], [5] family of approximations, and how the certified SORM can be extended to a broader class.

The limitation is that the global complexity bound $M$ cannot generally be identified from finite point evaluations alone; it must be justified through physical reasoning, analytical arguments, or validated numerical procedures. Anchoring information $J$ supplies only the data side of the certificate and does not by itself determine $M$; data-based bounds on $M$ are probabilistic, carrying their own coverage or confidence allowance, and are not deterministic. Classical reliability theory tends to neglect this requirement (accepting an optimizer's converged design point, heuristic hyperparameters, or a Taylor curvature at the accepted point) without stating the need to justify them. The present framework replaces this omission with an explicit, justified $M$ and $J$; the certificate is consequently only as informative as the knowledge supporting them. When no theorem- or verification-level bound is available, $M$ may be adopted as a Level C item, and the certificate is conditional on it (Section 2.3). If no bound at all is available, the mechanism does not apply, and the practitioner turns to whichever mechanism's knowledge input is available: Section 3.2.2 if a governing equation is known, Section 3.2.3 if the response is monotone, Section 3.2.4 if it has variational structure, or Section 3.2.5–Section 3.2.6 if only data are available.

### 3.2.2 Residual/stability certification

This mechanism applies when the response is governed by an equation whose residual can be computed and a stability estimate relates that residual to the solution error. The residual measures how accurately an approximate solution satisfies the governing equation, while stability converts this computable quantity into an error bound. Here $\mathcal{G}$ is the stability class and the underlying structure is operator stability [6], [7].

Let $u(x)$ satisfy $F_x(u) = 0$, and let $u_n(x)$ be an approximate solution with residual $r_n(x) = F_x(u_n(x))$. For a scalar response $q(x) = Q_x(u(x))$, where $Q_x$ is a bounded linear functional on $\mathcal{W}$, write the approximate response as $q_n(x) := Q_x(u_n(x))$. If the problem admits a stability estimate of the form

$$\| u(x) - u_n(x) \|_{\mathcal{W}} \leq M_{\text{stab}}(x) \; \| r_n(x) \|_{\mathcal{Y}'},$$

then the pointwise certificate is

$$B_q(x) = \| Q_x \|_{\mathcal{W}^*} \; M_{\text{stab}}(x) \; \| r_n(x) \|_{\mathcal{Y}'},$$

so that $|q(x) - q_n(x) \leq B_q(x)|$. For a limit state $g^*(x) = \Phi(q(x), x)$ with $\Phi$ Lipschitz in $q$ with constant $C_\Phi(x)$, the surrogate $g_n(x) = \Phi(q_n(x), x)$ has the certificate $B(x) = C_\Phi(x) B_q(x)$.

Because the governing equation $F_x$ depends on the uncertain input $x$, the stability constant is written as $M_{\text{stab}}(x)$; a validated uniform bound $\sup_x M_{\text{stab}}(x)$ over the certification domain may be used when it is available. For linear problems, this follows directly from the inverse operator; inf–sup conditions provide stability estimates for mixed formulations [8], [9]. For nonlinear problems, the constant may depend on the approximate solution and a validated neighborhood, as in Newton–Kantorovich estimates [10].

The mechanism requires a justified stability estimate and a computable bound on the residual norm over the relevant domain. Its strength is that it does not require a separate smoothness or curvature bound, while its limitation is that poor stability constants or unavailable stability moduli can make the certificate loose.

### 3.2.3 Monotone-function certification

This mechanism applies whenever the response provably varies in one direction with each input — the tip displacement of a bar, for instance, increases with the load and decreases with the stiffness and the area — with the monotonicity justified from physical principles rather than inferred from a finite sample. An evaluation at a single point then settles an entire quadrant of the input space, and no approximation basis, stability constant, curvature bound, or calibration data is required.

Monotonicity-based reliability bounds have been already developed by de Rocquigny [11], who introduced the Monotonous Reliability Methods (MRM) and progressively tightened failure-probability bounds using monotonicity-based designs. Bousquet [12] formalized this approach and developed a sequential estimator, while limit-state-surface approximation and convergence in monotone Monte Carlo settings is studied in [13].

Let $s_k \in \{-1, +1\}$ denote the monotonicity direction of coordinate $k$, and define the signed partial order

$$x \preceq_s x' \iff s_k(x'_k - x_k) \geq 0, \; k = 1, \ldots, d.$$

That is, $x \preceq_s x'$ means every input of $x$ is at least as unfavourable as the corresponding input of $x'$ (not smaller for a load, not larger for a stiffness), and monotonicity states that $x \preceq_s x'$ implies $g^*(x) \leq g^*(x')$. For exact evaluations $y_i = g^*(x_i)$, two comparable sampled points bound the response throughout the order interval between them:

$$y_i \leq g^*(x) \leq y_j \text{ whenever } x_i \preceq_s x \preceq_s x_j.$$

For coordinatewise monotonicity the order intervals are rectangular cells, and only their two extremal evaluations are needed, regardless of dimension.

Using all observations gives the pointwise envelopes

$$L_n(x) = \max_{i:\, x_i \preceq_s x} y_i, \; U_n(x) = \min_{i:\, x \preceq_s x_i} y_i,$$

with $\max \emptyset = -\infty$ and $\min \emptyset = +\infty$, so that $[L_n, U_n]$ encloses $g^*$ at every $x$, including points where only one end is finite. These bounds define the admissible class

$$\mathcal{G}_{\text{mono}} = \{h : h \text{ is nondecreasing w.r.t. } \preceq_s, \; h(x_i) = y_i\},$$

which contains $g^*$. The three regions then follow directly:

$$S^- = \{U_n \leq 0\} = \bigcup\nolimits_{i:\, y_i \leq 0} \{x : x \preceq_s x_i\}, \; S^+ = \{L_n > 0\} = \bigcup\nolimits_{i:\, y_i > 0} \{x : x_i \preceq_s x\},$$

$$A = \mathbb{R}^d \setminus (S^- \cup S^+), \; P_X(S^-) \leq P_f \leq 1 - P_X(S^+).$$

A point below a failed sample is certainly failed although $L_n = -\infty$ there, and a point above a safe sample is certainly safe although $U_n = +\infty$ there. The symmetric form $g_n = \frac{1}{2}(L_n + U_n)$, $B = \frac{1}{2}(U_n - L_n)$ must not be used to classify the remaining points: it sets $B = \infty$ wherever one end is infinite and thereby classifies as ambiguous every point that is bracketed on one side only, which is most of them. The symmetric form is used only where both ends are finite.

The strength of the mechanism is that it requires only a few true-response evaluations and no approximation basis, stability constant, curvature bound, or calibration data. Its limitations are that monotonicity must be justified for the physical response, not read off the samples, and that order-comparable samples become scarce as dimension increases: points that lie neither below a failed sample nor above a safe sample remain ambiguous. If the anchor evaluations or enclosures are mutually incompatible with the signed monotonicity (for example $x_1 \preceq_s x_2$ with $y_1 > y_2$) then no function in $\mathcal{G}_{\text{mono}}$ satisfies all constraints, $\mathcal{G}_{\text{mono}} = \emptyset$, and no certificate can be issued. The inconsistency is a diagnostic, not a numerical nuisance, and signals that the monotonicity assumption or the anchor data are wrong.

### 3.2.4 Certification under energy principles

This mechanism applies when the structural response admits an energy formulation, such as the minimum total potential-energy principle for displacement-based analysis or the minimum total complementary potential-energy principle for force-based analysis. These dual variational principles provide the basis for constructing two-sided bounds on a scalar response $q(x)$ [14].

In linear elasticity, the minimum potential energy principle gives a lower bound on compliance through a kinematically admissible displacement approximation, while the minimum complementary energy principle gives an upper bound through a statically admissible stress field. Their difference is the sum of the squared primal and dual energy errors [15], [16]. The enclosure converges as both approximations converge, provided the approximation spaces are nested and the dual reconstruction inherits that property.

For convex nonlinear materials, introduce an auxiliary-load value function

$$V_x(t) = \min_{u \in \mathcal{K}_x} \{\mathcal{E}_x(u) - F_x(u) - tQ_x(u)\},$$

where $\mathcal{K}_x$ is the admissible displacement set and $Q_x$ is the load functional conjugate to the response $q(x) = Q_x\left(u_x(0)\right)$. Under standard coercivity, lower-semicontinuity and strict-convexity conditions the minimizer is unique, so the directional derivative from Danskin's theorem collapses to a single value: the value function is concave, and $V_x'(0) = -q(x)$, provided it is differentiable at zero [17]. Certified primal–dual bounds $V_x^-(t) \leq V_x(t) \leq V_x^+(t)$ at $t = -h, 0, h$ therefore yield

$$\frac{V_x^-(-h) - V_x^+(0)}{h} \leq q(x) \leq \frac{V_x^+(0) - V_x^-(h)}{h}.$$

This bracket accounts for both the secant approximation and the energy-enclosure errors, and converges as $h \rightarrow 0$ when $V_x$ is differentiable at zero and the energy-enclosure errors are $o(h)$. Its validity requires a certified primal–dual enclosure at all three load levels, as justified through convex duality [18].

After transferring the response bounds to the performance function, denote the resulting endpoints by $L_g(x)$ and $U_g(x)$. The corresponding certificate is

$$g_n(x) = \frac{L_g(x) + U_g(x)}{2}, \; B(x) = \frac{U_g(x) - L_g(x)}{2}.$$

The transfer requires a known monotonicity or sensitivity relationship between the response and the limit state. Energy certification overlaps with residual/stability certification for quadratic coercive problems, but differs in its inference route: it bounds the response directly through admissible primal and dual fields rather than converting a residual into an error bound through a stability estimate. Its applicability requires a well-posed energy minimization problem and, for the nonlinear construction, strict convexity.

Mell, Rey and Schoefs [19] provide a direct application of the energy-principle mechanism in reliability analysis. Their starting point is the constitutive-relation error estimator

$$e_{\mathrm{CRE}}(u_H, \hat{\sigma}_H) = \| \hat{\sigma}_H - \mathbb{H} : \varepsilon(u_H) \|_{\mathbb{H}^{-1}, \Omega},$$

which gives the guaranteed energy-norm bound

$$\| u_{\mathrm{ex}} - u_H \|_E \leq e_{\mathrm{CRE}}(u_H, \hat{\sigma}_H).$$

For a linear quantity of interest $\tilde{L}(u)$, they introduce an adjoint problem and derive an output-error bound involving the product of the primal and adjoint constitutive-relation error (CRE) estimators:

$$| \tilde{L}(u_{\mathrm{ex}}) - \tilde{L}(u_H) - I_{H\tilde{H}} | \leq \frac{1}{2} \, e_{\mathrm{CRE}}(u_H, \hat{\sigma}_H) \, e_{\mathrm{CRE}}\left(\tilde{u}_H, \hat{\tilde{\sigma}}_H\right),$$

where $I_{H\tilde{H}}$ is the computable correction defined in their Eq (18). They report the resulting limit-state enclosure as

$$G^- \leq g^* \leq G^+, \; G^{\pm} = G^m \pm \frac{1}{2} \, e_{\mathrm{CRE}}(u_H, \hat{\sigma}_H) \, e_{\mathrm{CRE}}\left(\tilde{u}_H, \hat{\tilde{\sigma}}_H\right),$$

with $G^m$ defined in their Eq (19). Its reported half-width has precisely the form of the pointwise certificate required by the present framework.

For reliability estimation, they construct two support vector machine classifiers to identify the certainly failed, ambiguous, and certainly safe populations, and introduce a multi-fidelity strategy that uses the certified response signs to guide mesh refinement, concentrating finer finite-element evaluations near the limit state. The CRE enclosure is guaranteed under its admissibility assumptions; the support vector machine classification and probability-mass estimates require separate control of classification and finite Monte Carlo errors [19].

### 3.2.5 Scenario-based certification

When no validated deterministic pointwise bound is available, but the true response can be evaluated at independent samples from the target input distribution, a probabilistic certificate is obtained from scenario optimization. The construction and its theoretical justification are given in Part I, Section 4; the entry below states the mechanism as used in the certification library.

Let $D_N = \{(X_i, Y_i)\}_{i=1}^{N}$, $Y_i = g^*(X_i)$, with $X_i P_X$. Solve the convex scenario program

$$\min_{\theta \in \Theta} c(\theta) \text{ subject to } L_\theta(X_i) \leq Y_i \leq U_\theta(X_i),\ i = 1, \ldots, N,$$

where $c: \Theta \to \mathbb{R}$ is a fixed convex interval-width objective — typically the mean or maximum width $\mathbb{E}_X[U_\theta(X) - L_\theta(X)]$, chosen independently of the scenario sample — and $\Theta$ is a convex feasible set parameterizing interval predictors with $L_\theta \leq U_\theta$ throughout the certification domain. The solution gives $I_N(x) = \left[L_{\theta_N}(x), U_{\theta_N}(x)\right]$. Interval Predictor Models (IPMs) [21], [22], [23] are the practical parameterization; the contribution of the present work is their integration into the admissible-class framework, not the IPM construction itself.

Under the convex scenario theorem [24], [25], let $\zeta$ be a valid a priori bound on the support dimension. Then

$$P_{D_N}\{\eta(D_N) > \epsilon_{\mathrm{sc}}\} \leq \beta,\ \eta(D_N) = P_X(g^*(X) \notin I_N(X) \mid D_N).$$

With confidence at least $1 - \beta$, the fitted interval covers the true response on at least a fraction $1 - \epsilon_{\mathrm{sc}}$ of future inputs. The two levels are distinct: $1 - \epsilon_{\mathrm{sc}}$ is the population coverage of the predictor, $1 - \beta$ the confidence in that coverage statement over the training sample.

Define $P_c^{\mathrm{sc}} = P_X(U_N \leq 0)$ and $M_{\mathcal{A}}^{\mathrm{sc}} = P_X(L_N \leq 0 < U_N)$. On the scenario-validity event,

$$\max\{0,\ P_c^{\mathrm{sc}} - \epsilon_{\mathrm{sc}}\} \leq P_f \leq \min\{1,\ P_c^{\mathrm{sc}} + M_{\mathcal{A}}^{\mathrm{sc}} + \epsilon_{\mathrm{sc}}\},$$

with pre-clipping width $W_{\mathrm{sc}} = M_{\mathcal{A}}^{\mathrm{sc}} + 2\epsilon_{\mathrm{sc}}$. The ambiguity mass accounts for unresolved predictions, the miscoverage allowance for possible incorrect ones; estimating the endpoint probabilities by Monte Carlo adds statistical margins as in Part I.

The a priori bound $\zeta$ may be conservative. The wait-and-judge refinement [26] replaces it by the support complexity $s_N^*$ of the fitted solution, tightening $\epsilon_{\mathrm{sc}}$ without reducing the parameterization. Nonconvex scenario programs require separate consistency conditions [27], [28].

Scenario optimization is not a variance-reduction method: the same evaluations could be used directly for Monte Carlo estimation. Its value is a reusable interval predictor with controlled population coverage, usable in subsequent reliability assessments or reliability-based design optimization.

### 3.2.6 Conformal certification

Assume calibration observations $D_{cal} = \{(X_i, Y_i)\}_{i=1}^{n}$ with $Y_i = g^*(X_i)$ are available, with $X_i$ drawn from $P_X$ (more generally, exchangeable with the future test input), and that $g_n$ and the score function were fixed without using $D_{cal}$. Split-conformal prediction [29], [30], [31] then gives a probabilistic certificate. It is neither deterministic nor assumption-free, and its premises are (P1) calibration and test inputs i.i.d. from $P_X$ (exchangeability suffices for marginal coverage, i.i.d. is used below for the high-confidence form), (P2) $g_n$ and the score fixed in advance, (P3) exact evaluations of $g^*$ or enclosed errors, (P4) no distribution shift between calibration and use.

With scores $S_i = |g_n(X_i) - Y_i|$ and

$$k = \lceil (n+1)(1-\alpha) \rceil \leq n \quad \Leftrightarrow \quad n \geq 1/\alpha - 1,$$

let $\hat{q} = S_{(k)}$ be the $k$-th smallest score and $B(x) \equiv \hat{q}$ (or $B(x) = \hat{q}\,\sigma(x)$ with $\sigma$ fixed in advance, for a locally weighted score). Then, over $D_{cal}$ and a new input $X$,

$$P(|g^*(X) - g_n(X)| \leq \hat{q}) \geq 1 - \alpha.$$

Here $B$ is a statement about the procedure, not a pointwise bound: no admissible class $\mathcal{G}$ is defined, and the certificate is the tuple $(g_n, \hat{q}, \alpha, n)$.

Marginal coverage does not by itself make $[P_c, P_c + M_{\mathcal{A}}]$ valid, because inputs with $|g^* - g_n| > \hat{q}$ can lie in the “certain” regions and flip a classification. Write $L = g_n - B$, $U = g_n + B$, $P_c = P_X(g_n \leq -B)$, $M_{\mathcal{A}} = P_X(-B < g_n \leq B)$, and $\eta(D_{\text{cal}}) = P_X(|g^*(X) - g_n(X)| > B(X) \mid D_{\text{cal}})$. The reliability interval is displayed with clipping:

$$P_f \in [\max(0, P_c - \epsilon_{\text{conf}}),\ \min(1, P_c + M_{\mathcal{A}} + \epsilon_{\text{conf}})].$$

This holds with confidence at least $1 - \delta_{\text{conf}}$ over the calibration data. Its expectation-level form, valid over repeated calibration sets and not for a realized one, is $[E(P_c) - \alpha,\ E(P_c + M_{\mathcal{A}}) + \alpha]$ (Part I, Corollary 4.1 [1]). In the computable version, the endpoints are $\ell_{CP}(C_c, N_{MC}, \delta_{MC}/2)$ and $u_{CP}(C_u, N_{MC}, \delta_{MC}/2)$, and the confidence is $1 - \delta_{\text{conf}} - \delta_{MC}$ [32].

This approach is a well-developed method [33], [34], [35], [36], [37], it still has some limitations: (i) The bracket is informative only if $\epsilon_{\text{conf}}$ is small compared with the probability to be resolved. Even with $k = n$, $\epsilon_{\text{conf}} = 1 - \delta^{1/n}$; at $\delta = 0.01$, reaching $\epsilon_{\text{conf}} \leq 10^{-4}$ requires $n \geq 46{,}050$ evaluations of $g^*$. (ii) A certificate of this kind is Level S (see Table 1).

## 3.3 Composition of multiple certificates

The certification mechanisms of Section 3.2 use different forms of knowledge, and their applicability may overlap. When multiple mechanisms provide valid enclosures of the same response, their certificates can be combined in one of three ways. Deterministic pointwise certificates compose by intersection of the component enclosures. Probabilistic coverage certificates also compose by intersection, but require an additional allowance for miscoverage and confidence. When the input domain is partitioned into deterministically classified and probabilistically certified regions, the certificates combine by probability-weighted regional accounting rather than pointwise intersection. The three cases are treated separately.

### 3.3.1 Deterministic composition

Suppose two deterministic certificates $(g_{n,i}, \mathcal{G}_i, B_i, \mathcal{L}_i)$, $i = 1,2$, are valid for the same true response, so that $g^* \in \mathcal{G}_1 \cap \mathcal{G}_2$. Define

$$L_i(x) = g_{n,i}(x) - B_i(x),\ U_i(x) = g_{n,i}(x) + B_i(x).$$

Their intersection gives

$$L_{\text{int}}(x) = \max_i L_i(x),\ U_{\text{int}}(x) = \min_i U_i(x).$$

Since every component contains $g^*(x)$, the intersection is non-empty and remains a valid enclosure. Its midpoint and radius define the composed surrogate and certificate:

$$g_n^{\text{int}}(x) = \frac{L_{\text{int}}(x) + U_{\text{int}}(x)}{2},\ B_{\text{int}}(x) = \frac{U_{\text{int}}(x) - L_{\text{int}}(x)}{2}.$$

The corresponding admissible class is $\mathcal{G}_{\mathrm{int}} = \mathcal{G}_1 \cap \mathcal{G}_2$, and the deterministic part of its label is the weakest of the component items’ levels (Section 2.3). The resulting reliability interval is $\left[P_c^{\mathrm{int}},\ P_c^{\mathrm{int}} + M_{\mathcal{A}}^{\mathrm{int}}\right]$, where

$$P_c^{\mathrm{int}} = P_X(U_{\mathrm{int}}(X) \le 0),\ M_{\mathcal{A}}^{\mathrm{int}} = P_X\left(L_{\mathrm{int}}(X) \le 0 < U_{\mathrm{int}}(X)\right).$$

Because the intersection is contained in each component interval, the pointwise enclosure is no wider than any individual certificate. With this disjoint boundary convention — the certainly-failed set is $\{U \le 0\}$, the ambiguous set is $\{L \le 0 < U\}$, and the certainly-safe set is $\{L > 0\}$ — the resulting reliability interval is also no wider than any component interval.

### 3.3.2 Probabilistic composition

A probabilistic certificate provides population coverage rather than pointwise containment. For component $j = 1, \ldots, m$, let $I_j(x; D_j) = \left[L_j(x; D_j), U_j(x; D_j)\right]$ be its interval predictor, and define its population miscoverage as $\eta_j(D_j) = P_X\{g^*(X) \notin I_j(X; D_j)\}$. Suppose each component satisfies

$$P_{D_j}\{\eta_j(D_j) > \epsilon_j\} \le \beta_j.$$

The collection of components and the composition rule are assumed to be specified independently of the observed component data. If components are selected or tuned using these data, the validity guarantee must additionally account for this selection, for example through simultaneous coverage over the candidate components or an appropriate adjustment.

The composed predictor is obtained by intersecting the component intervals wherever their intersection is nonempty. If the intersection is empty, it is replaced by the uninformative interval $\mathbb{R}$:

$$I_{\mathrm{comp}}(x) = \begin{cases} \bigcap_{j=1}^{m} I_j(x), & \bigcap_{j=1}^{m} I_j(x) \ne \emptyset, \\ \mathbb{R}, & \text{otherwise.} \end{cases}$$

This convention ensures that an empty intersection is not interpreted as an informative prediction. Failure of the composed predictor to contain $g^*(x)$ implies that at least one component predictor fails. Consequently, for any fixed realization of the component datasets,

$$\eta_{\mathrm{comp}}(D_1, \ldots, D_m) \le \min\left\{1, \sum_{j=1}^{m} \eta_j(D_j)\right\}.$$

Applying the union bound to the component validity events gives

$$P_{D_1, \ldots, D_m}\{\eta_{\mathrm{comp}} \le \epsilon_{\mathrm{comp}}\} \ge 1 - \beta_{\mathrm{comp}},$$

where

$$\epsilon_{\mathrm{comp}} = \min\left\{1, \sum_{j=1}^{m} \epsilon_j\right\},\ \beta_{\mathrm{comp}} = \min\left\{1, \sum_{j=1}^{m} \beta_j\right\}.$$

No independence between component datasets is required. If all component validity events coincide, the confidence bound improves to $1 - \min_j \beta_j$. Using the same dataset alone does not imply that these events coincide. The sum of the miscoverage allowances is generally unimprovable using only the individual bounds: disjoint component miss-regions can attain the sum.

When deterministic and probabilistic certificates are combined, first intersect the deterministic enclosures as in Section 3.3.1 and then intersect the result with the probabilistic predictors. If this intersection is empty, retain the deterministic enclosure as the fallback. Since the deterministic enclosure already contains $g^*$ pointwise, it introduces no additional miscoverage allowance. The composed miscoverage is therefore bounded by the sum of the probabilistic allowances, with the same confidence guarantee.

For ordinary split conformal prediction, the expectation-level guarantee $E_D[\eta(D)] \leq \alpha$ is not itself a high-confidence statement about the realized predictor. Markov's inequality provides the distribution-free conversion $P_D\{\eta(D) > \epsilon\} \leq \frac{\alpha}{\epsilon}.$ Thus, for a desired confidence of at least $1 - \beta_{\mathrm{CP}}$, a valid Markov-based miscoverage allowance is $\epsilon_{\mathrm{CP}}^{\mathrm{Markov}} = \min\left\{1, \frac{\alpha}{\beta_{\mathrm{CP}}}\right\}.$

When $\alpha < \beta_{\mathrm{CP}}$, this gives a nontrivial allowance; when $\alpha \geq \beta_{\mathrm{CP}}$, Markov's inequality yields only the trivial allowance $\epsilon_{\mathrm{CP}}^{\mathrm{Markov}} = 1$, and the corresponding reliability bracket is vacuous. This conversion is valid but can be conservative. When stronger distributional assumptions are available, a sharper allowance can be obtained from the corresponding distribution of the realized miscoverage.

For an interval predictor with composed endpoints $L_{\mathrm{comp}}$ and $U_{\mathrm{comp}}$, define

$$P_c^{\mathrm{comp}} = P_X\{U_{\mathrm{comp}}(X) \leq 0\},$$

$$M_{\mathcal{A}}^{\mathrm{comp}} = P_X\{L_{\mathrm{comp}}(X) \leq 0 < U_{\mathrm{comp}}(X)\}.$$

On the event that the composed population miscoverage does not exceed $\epsilon_{\mathrm{comp}}$, the structural failure probability satisfies

$$\max\{0, P_c^{\mathrm{comp}} - \epsilon_{\mathrm{comp}}\} \leq P_f \leq \min\{1, P_c^{\mathrm{comp}} + M_{\mathcal{A}}^{\mathrm{comp}} + \epsilon_{\mathrm{comp}}\}.$$

This interval therefore contains $P_f$ with confidence at least $1 - \beta_{\mathrm{comp}}$. Estimating its endpoint probabilities by Monte Carlo requires additional statistical confidence margins, as discussed in Part I.

The composed certificate is reported together with its reliability interval, total miscoverage allowance, and confidence level. The interval is the result of analysis; the component certificates and their assumptions constitute the supporting evidence.

### 3.3.3 Hybrid deterministic–probabilistic certification

The preceding composition rules combine certificates over the same input domain, by intersecting their enclosures. A complementary approach combines different certification mechanisms over distinct regions of the input space, using deterministic information wherever available and probabilistic certification on the unresolved regions.

#### 3.3.3.1 Regional certification

Partition the input space into a deterministically failed region $\mathcal{R}^-$, a deterministically safe region $\mathcal{R}^+$, and pairwise disjoint unresolved regions $\mathcal{H}_1, \ldots, \mathcal{H}_J$; $\mathcal{X} = \mathcal{D}^- \mathbin{\dot{\cup}} \mathcal{D}^+ \mathbin{\dot{\cup}} (\dot{\cup}\, \mathcal{H}_j)$, where the deterministic classifications satisfy $g^*(x) \leq 0$ on $\mathcal{R}^-$, $g^*(x) > 0$ on $\mathcal{R}^+$.

The partition is fixed independently of the regional certification data. If obtained from training information $T$, the guarantees below hold conditionally on $T$, with fresh regional data independent of $T$; averaging over $T$ gives the unconditional guarantee.

Let $\pi_j = P_X(\mathcal{H}_j)$, omitting zero-mass regions. For each remaining region, construct an interval predictor $I_j(x; D_j) = \left[\underline{g}_j(x; D_j), \bar{g}_j(x; D_j)\right]$, $\underline{g}_j \leq \bar{g}_j$, with conditional population miscoverage $\eta_j(D_j) = P_X\left(g^*(X) \notin I_j(X; D_j) \mid X \in \mathcal{H}_j\right).$ Suppose $P_{D_j}\{\eta_j(D_j) \leq \varepsilon_j\} \geq 1 - \beta_j$, with regional observations $X_{j,i} P_X(\cdot \mid X \in \mathcal{H}_j).$ As an example, scenario optimization and regional conformal calibration can supply these guarantees under their respective assumptions; marginal conformal coverage under $P_X$ does not by itself give conditional coverage within $\mathcal{H}_j$. Define

$$E_{\text{reg}}(D) = \bigcup_{j=1}^{J} \{X \in \mathcal{H}_j : g^*(X) \notin I_j(X; D_j)\}, \ \Lambda_{\text{reg}} = \sum_{j=1}^{J} \pi_j \, \varepsilon_j.$$

Since the regions are disjoint, $P_X \left( E_{\text{reg}}(D) \right) = \sum_j \pi_j \, \eta_j(D_j)$, and a union bound gives

$$P_D \left\{ P_X \left( E_{\text{reg}}(D) \right) \leq \Lambda_{\text{reg}} \right\} \geq 1 - \sum_{j=1}^{J} \beta_j. \tag{3.1}$$

No independence between regional datasets is required; the bound is nonvacuous when $\sum_j \beta_j < 1$. Within $\mathcal{H}_j$, define $C_j = \left\{ \bar{g}_j \leq 0 \right\}$, $\mathcal{A}_j = \left\{ \underline{g}_j \leq 0 < \bar{g}_j \right\}$, $S_j = \left\{ \underline{g}_j > 0 \right\}$, all intersected with $\mathcal{H}_j$. Let $\mathcal{A} = \bigcup_j \mathcal{A}_j$ and

$$P_c^{\text{det}} = P_X(\mathcal{R}^-), \ P_c^{\text{reg}} = \sum_j P_X \left( C_j \right), \ P_c = P_c^{\text{det}} + P_c^{\text{reg}}, \ M_{\mathcal{A}} = P_X(\mathcal{A}).$$

For $M_{\mathcal{A}} > 0$, let $\theta_{\mathcal{A}} = P_X(g^*(X) \leq 0 \mid X \in \mathcal{A})$, with $M_{\mathcal{A}} \theta_{\mathcal{A}} = 0$ when $M_{\mathcal{A}} = 0$. On the event in (3.1), define

$$e^- = P_X \left( X \in \bigcup_j C_j, g^*(X) > 0 \right), \ e^+ = P_X \left( X \in \bigcup_j S_j, g^*(X) \leq 0 \right).$$

Both are disjoint subsets of $E_{\text{reg}}(D)$, so on the event in (3.1),

$$e^- + e^+ \leq P_X \left( E_{\text{reg}}(D) \right) \leq \Lambda_{\text{reg}}.$$

Decomposing $\{g^* \leq 0\}$ over the partition gives

$$P_f = P_c + M_{\mathcal{A}} \theta_{\mathcal{A}} - e^- + e^+,$$

with $e^-$ affecting only the lower endpoint and $e^+$ only the upper. Hence

$$P_f \in \left[ \max\{0, P_c - \Lambda_{\text{reg}}\}, \ \min\{1, P_c + M_{\mathcal{A}} + \Lambda_{\text{reg}}\} \right] \tag{3.2}$$

with confidence at least $1 - \sum_j \beta_j$, provided $P_c^{\text{reg}}$ and $M_{\mathcal{A}}$ are computed exactly from the fitted predictors and $P_X$. If they are estimated, their margins must be propagated as in Part I Sectoin 3.3; mass estimation on the surrogate requires no high-fidelity evaluations, and simultaneous Clopper–Pearson limits for the regional masses can be used.

For $M_{\mathcal{A}} > 0$, draw fresh validation samples using randomness independent of $D$, with

$$X_{A,i} \mid D P_X \left( \cdot \mid X \in \mathcal{A}(D) \right), \ i = 1, \ldots, n_{\text{amb}}.$$

The draws are conditionally independent given $D$ (not necessarily unconditionally, since $\mathcal{A}(D)$ depends on $D$). Set $\hat{\theta}_{\mathcal{A}} = \frac{1}{n_{\text{amb}}} \sum_{i=1}^{n_{\text{amb}}} \mathbf{1} \left\{ g^*(X_{\mathcal{A},i}) \leq 0 \right\}$. By Hoeffding, conditionally on $D$, $| \hat{\theta}_{\mathcal{A}} - \theta_{\mathcal{A}} | \leq \sqrt{\frac{\ln(2/\delta)}{2n_{\text{amb}}}}$ with probability at least $1 - \delta$. With

$$\hat{P}_f = P_c + M_{\mathcal{A}} \hat{\theta}_{\mathcal{A}}, \ r_{\mathcal{A}} = \Lambda_{\text{reg}} + M_{\mathcal{A}} \sqrt{\frac{\ln(2/\delta)}{2n_{\text{amb}}}},$$

we obtain

$$P_f \in \left[ \max\{0, \hat{P}_f - r_{\mathcal{A}}\}, \ \min\{1, \hat{P}_f + r_{\mathcal{A}}\} \right]$$

with confidence at least $1 - \sum_j \beta_j - \delta$. Before clipping, this is narrower than (3.2) when $n_{\text{amb}} > 2\ln(2/\delta)$. On the joint event of probability at least $1 - \sum_j \beta_j - \delta$, both enclosures hold; their intersection is no wider than either and can be reported.

The global scenario approach is $J = 1, \mathcal{H}_1 = \mathcal{X}; \mathcal{R}^+ = \mathcal{R}^- = \emptyset$ gives a purely probabilistic regional certificate.

#### 3.3.3.2. Validation of surrogate-proposed regional classifications

When the regions are proposed by a surrogate without a validated pointwise enclosure, their classification errors must be assessed through independent high-fidelity validation.

Let $\hat{g}$ be a surrogate with proposed half-width $B_s \geq 0$, and define

$$\underline{g}_s(x) = \hat{g}(x) - B_s(x),\ \bar{g}_s(x) = \hat{g}(x) + B_s(x),$$

and the frozen partition $\hat{\mathcal{F}} = \{\bar{g}_s \leq 0\}$, $\hat{\mathcal{A}} = \{\underline{g}_s \leq 0 < \bar{g}_s\}$, $\hat{\mathcal{S}} = \{\underline{g}_s > 0\}$.

Write $\pi^F = P_X(\hat{\mathcal{F}})$, $\pi^A = P_X(\hat{\mathcal{A}})$, $\pi^S = P_X(\hat{\mathcal{S}})$; these are distinct from the $\pi_j$ of Section 3.3.3.1. The partition is fixed after training and before validation; data-dependent selection must be covered by an appropriate simultaneous guarantee.

For positive-mass regions define

$$q_F = P_X\left(g^*(X) > 0 \mid X \in \hat{\mathcal{F}}\right),$$

$$q_A = P_X\left(g^*(X) \leq 0 \mid X \in \hat{\mathcal{A}}\right),$$

$$q_S = P_X\left(g^*(X) \leq 0 \mid X \in \hat{\mathcal{S}}\right).$$

Then

$$P_f = \pi^F(1 - q_F) + \pi^A q_A + \pi^S q_S. \qquad (3.3)$$

This holds for any surrogate. If the proposed interval is a valid enclosure and $\hat{\mathcal{A}} = A$ (with $\mathcal{R}^{\pm} = \emptyset$), then $q_F = q_S = 0$, $\pi^F = P_c$, $\pi^A = M_{\mathcal{A}}$, and $q_A = \theta_{\mathcal{A}}$, so (3.3) reduces to $P_f = P_c + M_{\mathcal{A}}\theta_{\mathcal{A}}$.

Freeze the surrogate and partition, fix $n_F, n_A, n_S$ in advance, and draw fresh validation samples

$$X_{j,i} \mid \hat{\mathcal{R}}_j P_X\left(\cdot \mid X \in \hat{\mathcal{R}}_j\right),\ j \in \{F, A, S\},$$

independent of surrogate training and selection. Here $n_A$ is the sample size in $\hat{\mathcal{A}}$, distinct from $n_{\text{amb}}$. With high-fidelity enclosures $g^*(X_{j,i}) \in [g_{j,i}^-, g_{j,i}^+]$, define the definite and possible outcome counts

$$k_F^- = \sum_i \mathbf{1}\{g_{F,i}^- > 0\}, k_F^+ = \sum_i \mathbf{1}\{g_{F,i}^+ > 0\},$$

$$k_A^- = \sum_i \mathbf{1}\{g_{A,i}^+ \leq 0\}, k_A^+ = \sum_i \mathbf{1}\{g_{A,i}^- \leq 0\},$$

$$k_S^- = \sum_i \mathbf{1}\{g_{S,i}^+ \leq 0\}, k_S^+ = \sum_i \mathbf{1}\{g_{S,i}^- \leq 0\}.$$

The true counts $K_j$ of the relevant outcomes (safe responses in $\hat{\mathcal{F}}$, failures in $\hat{\mathcal{A}}$, failures in $\hat{\mathcal{S}}$) satisfy $k_j^- \leq K_j \leq k_j^+$, with equality for exact evaluations.

Let $\underline{q}_{\text{CP}}(k, n, \gamma)$, $\bar{q}_{\text{CP}}(k, n, \gamma)$ be the one-sided Clopper–Pearson limits at tail $\gamma$. Allocate $\sum_j (\delta_j^- + \delta_j^+) \leq \delta$ and set

$$q_j^- = \underline{q}_{\text{CP}}\left(k_j^-, n_j, \delta_j^-\right),\ q_j^+ = \bar{q}_{\text{CP}}\left(k_j^+, n_j, \delta_j^+\right),\ j \in \{F, A, S\}.$$

Then, with confidence at least $1 - \delta$,

$$\begin{aligned} P_f \in [&\pi^F(1 - q_F^+) + \pi^A q_A^- + \pi^S q_S^-, \\ &\min\{1, \pi^F(1 - q_F^-) + \pi^A q_A^+ + \pi^S q_S^+\}]. \end{aligned} \qquad (3.4)$$

This is Part I Theorem 4.4 under the map

$$w_- \to \pi^F,\ r_- \to q_F,\ w_A \to \pi^A,\ r_A \to q_A,\ w_+ \to \pi^S,\ r_+ \to q_S,$$

with the definite/possible count construction $k_j^{\mp}$ the only new ingredient for enclosed evaluations. The bracket converges to $P_f$ as the sample sizes increase, provided response signs are resolved.

A more economical variant uses upper limits only for $q_F, q_S$ and two-sided limits for $q_A$; it is valid but need not converge, with limiting width $W_\infty = \pi^F q_F + \pi^S q_S$. It is useful when the outer classifications are already trusted and the budget is tight.

If the masses are estimated, let $\underline{\pi}^j \leq \pi^j \leq \bar{\pi}^j$ hold simultaneously with confidence $1 - \delta_\pi$; replacing $\pi^j$ in the lower endpoint by $\underline{\pi}^j$ and in the upper endpoint by $\bar{\pi}^j$ gives confidence $1 - \delta - \delta_\pi$. The masses depend only on the input distribution and frozen partition and require no high-fidelity evaluations.

Finally, the regional miscoverage

$$\eta_j = P_X \left( g^*(X) \notin \left[ \underline{g}_s(X), \bar{g}_s(X) \right] \mid X \in \hat{\mathcal{R}}_j \right)$$

is distinct from the classification probabilities $q_j$: $q_F \leq \eta_F$ and $q_S \leq \eta_S$, but no such inequality holds for $q_A$ (a valid interval may cover the true response throughout $\hat{\mathcal{A}}$ while $q_A = 1/2$). Classification validation therefore needs only reliable response signs at validation points, not a validated interval everywhere.

## 3.4 Anchoring for refinement of admissible classes

The approach developed in the following differs from that of Section 3.3.3, where deterministic and random sampling are combined, with random samples generated within the ambiguity region according to a probabilistic certificate. Here, the focus shifts from sampling as part of a probabilistic certification procedure to using the information acquired through function evaluations to refine the admissible class. To make this distinction explicit, we introduce the concept of an anchor, defined as a point at which the original performance function has been evaluated. Accordingly, any strategy that selects locations for evaluating the performance function, including classical sampling approaches or active learning, can be viewed as an anchor-selection strategy. Although sampling is traditionally associated with statistical estimation, the resulting evaluations also provide information about the performance function and can therefore be used as pointwise constraints to refine the admissible class.

From this perspective, the following subsections develop a framework for shifting from classical sampling toward anchoring: identifying informative evaluation locations with the specific objective of refining admissible classes and reducing the resulting ambiguity, rather than relying on the selected samples to estimate the failure probability. The evaluation locations, together with their valid high-fidelity response enclosures, are retained as pointwise constraints on an independently justified admissible class.

The sampling strategy determines where model evaluations are obtained and thus how effectively the admissible class is refined. However, sampling alone cannot establish the behaviour of the performance function at unevaluated points: the absence of observed failures does not imply safety. Safety and failure classifications must follow from the certified bounds, while uncertainty in estimating the corresponding probability masses is treated separately.

### 3.4.1 Classical simulation methods and ambiguity reduction

The role of classical simulation-based estimates within certified reliability theory was clarified in Part I. The literature documents cases in which Subset Simulation chains fail to explore disconnected failure regions, or importance-sampling proposals inadequately represent important portions of the failure domain, producing inaccurate estimates that conventional convergence diagnostics may not reveal [38], [39]: the output of a run that missed a failure region is indistinguishable from the output of a run that explored it. A classical simulation estimate can therefore appear plausible while overlooking important contributions to the failure probability.

Reinterpreting the evaluation locations selected by these methods as anchors offers a different way of using the acquired information. We define an anchor as a retained pair consisting of an evaluation location and a valid enclosure of the target response at that location,

$$\text{anchor}_i = (x_i,\ [y_i^-, y_i^+]),\ y_i^- \leq g^*(x_i) \leq y_i^+.$$

Each high-fidelity evaluation is incorporated as a pointwise constraint on the admissible class, not as an independent statistical observation or evidence of safety elsewhere.

Let an exploratory procedure select locations $x_1, \ldots, x_n$, and let the corresponding response enclosures be $\left[\underline{y}_i, \bar{y}_i\right]$. These enclosures constrain the declared target performance function $g^*$, with exact evaluations corresponding to $\underline{y}_i = \bar{y}_i = g^*(x_i)$. The refined admissible class is

$$\mathcal{G}_n = \left\{ g \in \mathcal{G}_0 \colon \underline{y}_i \leq g(x_i) \leq \bar{y}_i\ , i = 1, \ldots, n \right\},$$

and, provided the initial class and response enclosures are valid, $g^* \in \mathcal{G}_n \subseteq \mathcal{G}_0$.

This inclusion holds for arbitrary evaluation locations, including adaptively selected or dependent locations generated by Subset Simulation or sequential Importance Sampling; no i.i.d. sampling assumption is required, and the inclusion does not rely on the product-of-conditional-probabilities estimator used by those methods. If response enclosures have probabilistic validity, their simultaneous coverage must be established separately. Refinement therefore depends on both the evaluation locations and the propagation mechanism of the admissible class, not on the locations alone. Importantly, this does not contradict the finite-information impossibility result of Part I: under a continuous input distribution, finitely many pointwise constraints alone cannot generally reduce the global reliability interval. Such reduction requires independently justified structural assumptions — such as Lipschitz continuity, monotonicity, bounded derivatives, or stability estimates — that propagate the anchor information between evaluation points. Consequently, unexplored failure regions remain ambiguous whenever the available mechanisms cannot resolve them; absence of sampled failures is never evidence of safety.

For example, suppose the admissible functions satisfy the independently justified Lipschitz condition

$$| g(x) - g(x') | \leq L\, d(x, x'),\ \forall x, x' \in \mathcal{X},$$

where $L$ is a global Lipschitz constant—equivalently, when $g$ is differentiable, an upper bound on the largest gradient magnitude over the input domain—and $d$ measures the distance between two input points. The anchor evaluations then give lower and upper bounds

$$g_L(x) = \max_i \{y_i^- - L\, d(x, x_i)\},\ g_U(x) = \min_i \{y_i^+ + L\, d(x, x_i)\},$$

so that $g_L(x) \leq g^*(x) \leq g_U(x)$. The anchor intervals are compatible with the Lipschitz condition if and only if

$$y_i^- \leq y_j^+ + L\, d(x_i, x_j),\ \forall i, j.$$

When this condition holds, the two bounds are the tightest possible pointwise bounds within the class of all $L$-Lipschitz functions satisfying the evaluations. Intersecting them with the initial certificate $B_0$ gives

$$L_{\text{new}}(x) = \max\{g_n(x) - B_0(x),\ g_L(x)\},$$

$$U_{\text{new}}(x) = \min\{g_n(x) + B_0(x),\ g_U(x)\}.$$

Both enclosures contain $g^*(x)$, so their intersection $[L_{\text{new}}(x), U_{\text{new}}(x)]$ is nonempty and contains $g^*(x)$. The corresponding certificate is centred at the midpoint,

$$g_{\text{new}}(x) = \frac{1}{2}\left(L_{\text{new}}(x) + U_{\text{new}}(x)\right),\ B_{\text{new}}(x) = \frac{1}{2}\left(U_{\text{new}}(x) - L_{\text{new}}(x)\right).$$

This is the tightest symmetric certificate consistent with the intersection, and it satisfies $B_{\mathrm{new}} \leq B_0$. It coincides with the pointwise-optimal certificate of the admissible class whenever the intersection equals the pointwise range of $\mathcal{G}_{\mathcal{D}}$, which holds when the active bound is attainable in $\mathcal{G}_{\mathcal{D}}$ at every $x$. A certificate kept symmetric about $g_n$ would enlarge the enclosure and could shrink the certainly-failed region.

A useful special case arises when physical information establishes

$$g^*(x) = g_n(x) - r(x),\ r(x) \geq 0.$$

If $r$ is independently known to be $L_r$-Lipschitz and the evaluations establish $r(x_i) \leq r_i^+$, then

$$r_{new}(x) = \min\left\{r_0(x),\ \min_i[r_i^+ + L_r\, d(x, x_i)]\right\}$$

is an upper bound on $r$, where $r_0$ is an initial deterministic bound; for an initial symmetric certificate, $r_0 = B_0$. Consequently,

$$g^*(x) \in [g_n(x) - r_{new}(x),\ g_n(x)].$$

This one-sided enclosure preserves the known physical ordering and avoids unnecessarily widening the bounds in both directions.

Adding valid evaluations produces nested admissible classes. When the resulting enclosures are also nested, the certainly-failed region can only increase, the ambiguous region can only decrease, and the reliability interval can only become narrower, provided the target, input distribution, and structural assumptions remain unchanged. For parameter-dependent targets, evaluations at $\theta$ can be transferred to $\theta'$ only if an independently justified sensitivity bound is available:

$$|g^*(x; \theta') - g^*(x; \theta)| \leq L_\theta(x) \|\theta' - \theta\|.$$

The corresponding evaluation intervals must then be widened by this allowance.

The most useful locations for refinement are generally in the current ambiguity region

$$\mathcal{A}_0 = \{x: L_0(x) \leq 0 < U_0(x)\},$$

rather than simply in the failure region. Under a valid enclosure,

$$C_0 \subseteq F^* \subseteq C_0 \cup \mathcal{A}_0,$$

where $C_0 = \{x: U_0(x) \leq 0\}$ is the certainly-failed region. Evaluations in $C_0$ do not directly reduce the ambiguous mass $M_{\mathcal{A}}$, whereas evaluations in or near $\mathcal{A}_0$ may resolve uncertainty about the failure boundary. However, evaluations outside $\mathcal{A}_0$ can also be useful when the structural bounds allow their information to propagate into it.

For illustrative purpose, we consider two case examples. Case 1 is a well-known counterexample in which traditional Subset Simulation fails to adequately explore the important failure region [38], [39]. The perfromance function is defiend as

$$g^*(\boldsymbol{U}) = \frac{30}{q_1(\boldsymbol{U})^2+2} + \frac{20}{q_2(\boldsymbol{U})^2+2} - 5,$$

where $q_1 = (\boldsymbol{U} - \boldsymbol{\mu}_1)^T D_1 (\boldsymbol{U} - \boldsymbol{\mu}_1)$, $D_1 = \mathrm{diag}(4/9, 1/25)$, $\boldsymbol{\mu}_1 = (-2, 0)$; $q_2 = (\boldsymbol{U} - \boldsymbol{\mu}_2)^T D_2 (\boldsymbol{U} - \boldsymbol{\mu}_2)$, $D_2 = \mathrm{diag}(1/4, 1/25)$, $\boldsymbol{\mu}_2 = (2.5, 0.5)$, and $U \sim \mathcal{N}(0, I_2)$.

An independent crude Monte Carlo simulation with $10^8$ samples gives the reference estimate $\hat{P}_{f,\mathrm{MC}} = 1.915 \times 10^{-5}$ (with 95% confidence interval $[1.831 \times 10^{-5},\ 2.003 \times 10^{-5}]$).

Subset Simulation is run with 200 samples per level, conditional probability $p_0 = 0.1$, proposal standard deviation 1.5, and at most 10 conditional transitions (1820 function evaluations), returning an estimate of $1.7 \times 10^{-10}$. The Subset Simulation estimate is largely smaller than the independent MCS estimate, illustrating how relying solely on the sampling-based point estimate can produce a severely misleading result in this case. Figure 1 shows how the geometry of the performance function leads to a misleading transition of the initial sample population, preventing it from reaching the important failure region. The problem is studied in [38] in detil.

As the available knowledge, consider the globally justified Lipschitz bound $L = 13.5$, for which $\sup_{\boldsymbol{u} \in \mathbb{R}^2} |\nabla g^*(\boldsymbol{u})| \leq 13.436 < 13.5$, and the exact anchor $g^*(0,0) = 5.285$. The initial lower and upper envelopes are

$$g_L^{(0)}(\boldsymbol{u}) = g^*(0,0) - L \parallel \boldsymbol{u} \parallel, \; g_U^{(0)}(\boldsymbol{u}) = g^*(0,0) + L \parallel \boldsymbol{u} \parallel.$$

Consequently, the certainly-failed mass is zero, and the initial deterministic reliability interval is $P_f \in [0, 0.926]$. This initial enclosure is analytically obtained and exact for the single-anchor Lipschitz admissible class.

In the proposed approach, the Subset Simulation probability estimate is not used in the certification. Instead, only the evaluation locations and their responses are retained as anchors, including responses to rejected Metropolis proposals, since every evaluated response provides a valid pointwise constraint. The 1820 evaluations, together with the origin anchor, give 1821 unique anchors. Propagating these evaluations through the Lipschitz envelopes and applying conservative whole-cell classification gives $P_f \in [5.53 \times 10^{-8}, \; 3.310 \times 10^{-3}]$, in which validity is conditional on the Lipschitz bound and the exact anchor responses.

The resulting enclosure contains the independent Monte Carlo simulation reference and its confidence interval, whereas the Subset Simulation point estimate lies below the certified lower bound by a factor of approximately 325. This example demonstrates that even when the Markov chains fail to adequately explore the important failure region, their evaluated proposals can still be used as anchors without compromising the validity of the structural enclosure. The relatively wide resulting interval, however, reveals that the selected evaluations have not sufficiently constrained the failure probability. Thus, anchoring does not turn inadequate exploration into accurate estimation; it provides a mathematically justified bound that exposes the uncertainty left unresolved by the sampling strategy.

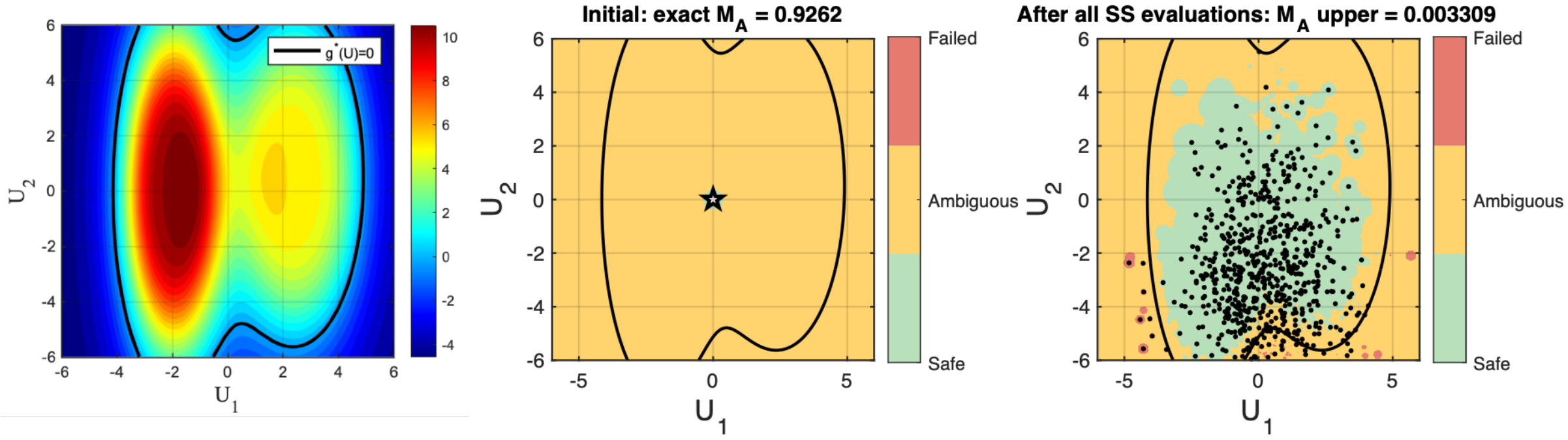

Fig. 1. Subset Simulation samples can serve as anchors for certified reliability analysis, even when the Markov chain Monte Carlo transition fails to reach an important failure region

Case 2 presents a problem that subset simualtion visits the correct failure region. The performance function is [40]

$$g^*(\boldsymbol{U}) = 7 - \left( 8e^{-[(U_1+3)^2+(U_2+3)^2]} + 2e^{-[(U_1-3)^2+(U_2-2)^2]} + 1 + \frac{(U_1+2)(U_2+2)}{10} \right),$$

with $\boldsymbol{U} \sim \mathcal{N}(\boldsymbol{0}, \boldsymbol{I}_2)$ on $D = [-7,7]^2$.

An independent direct Monte Carlo simulation with $10^8$ samples gives $\hat{P}_f^{\mathrm{MCS}} = 3.0820 \times 10^{-5}$, with a 95% confidence interval $[2.9741 \times 10^{-5}, 3.1928 \times 10^{-5}]$.

Subset Simulation is run with 200 samples per population, $p_0 = 0.1$, and up to 10 conditional transitions, for a total of 1757 evaluations, and returns a point estimate of $4.028 \times 10^{-6}$. Although sequential sampling can transfer samples toward the correct failure region, insufficient samples prevent Subset Simulation from providing a proper approximation of the failure probability—and, moreover, no internal diagnostic indicates whether its estimate is correct.

The available knowledge consists of the bound $L = 9.9$ on $D$, justified by $\sup_D \parallel \nabla g^* \parallel \leq 9.85 < 9.9$, and one exact anchor $g^*(0,0) = 5.6$. The initial certified interval based on this knowledge is $[0, 0.852]$. Together with the origin anchor, the 1757 subset-simulation evaluations give 1758 unique anchors. In the proposed certified approach developed in this section, these refine the interval to $[1.07 \times 10^{-6}, 1.00 \times 10^{-4}]$, which includes the true failure probability.

The resulting reliability enclosures are presented in Table 3. The results are deterministic conditional on the justified Lipschitz bound and the exact anchor evaluations. In both examples, the anchor evaluations refine the admissible class, and the justified Lipschitz bound propagates their information to both sampled and unsampled locations. Consequently, the resulting structural reliability enclosure contains the true failure probability independently of whether Subset Simulation accurately explores the failure domain.

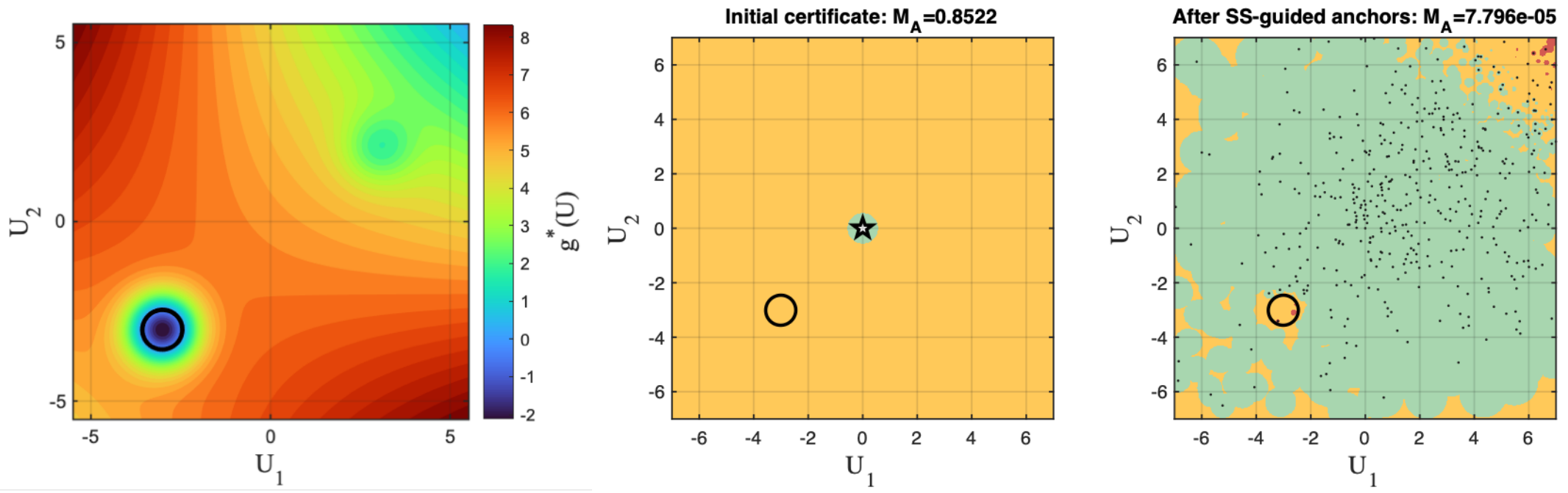

Fig. 2. When the Markov chain Monte Carlo transition successfully reaches the important failure region, the resulting certified upper bound on failure probability becomes sufficiently small

Table 3. Summary of the two cases using anchoring.

| Quantity | Case 1 | Case 2 |
| --- | --- | --- |
| Number of Subset Simulation sampels | 1821 | 1758 |
| Subset Simulation $P_f$ | $1.7 \times 10^{-10}$ | $4.03 \times 10^{-6}$ |
| Knowledge: Lipschitz bound $L$ | 13.5 | 9.9 |
| Initial certified interval | $[0, 0.9262]$ | $[0, 0.8522]$ |
| Refined certified interval | $[5.53 \times 10^{-8}, 3.31 \times 10^{-3}]$ | $[1.07 \times 10^{-6}, 1.00 \times 10^{-4}]$ |
| True $P_f$ | $1.915 \times 10^{-5}$ | $3.082 \times 10^{-5}$ |

### 3.4.2 Active ambiguity-based anchoring

The sequential sampling approach considered in the preceding section may generate useful anchors, but it is not specifically designed to reduce the width of the certified reliability interval. As Case 1 demonstrated numerically, the resulting interval may therefore remain wide. In the setting considered in Section 3.4.1, the Lipschitz certificate remains valid for any anchor set, provided the global Lipschitz bound is justified and the anchor responses satisfy the required assumptions. It is therefore natural to formulate the anchoring objective directly in terms of reducing the ambiguity mass $M_{\mathcal{A}}$, which is exactly the width of the certified interval. An anchor at $u$ with response $g^*(u)$ would reduce $M_{\mathcal{A}}$ by

$$\Delta M_{\mathcal{A}}\big(u, g^*(u)\big) = M_{\mathcal{A}}(\mathcal{D}_n) - M_{\mathcal{A}}\big(\mathcal{D}_n \cup \{(u, g^*(u))\}\big).$$

Since $g^*(u)$ is unknown before evaluation, this ideal criterion cannot be used directly. Two practical active ambiguity-based anchoring alternatives are considered: (A) expected reduction and (B) a geometric proxy.

If a predictive distribution $p(y \mid u, \mathcal{D}_n)$ for the response is available, expected reduction approach selects

$$\arg\max_{u \in \mathcal{U}_{\text{cand}}} \; \mathbb{E}_{Y_u \mid u, \mathcal{D}_n} \left[ \Delta M_{\mathcal{A}}(u, Y_u) \right],$$

where $\mathcal{U}_{\text{cand}}$ is the candidate set. Here, the predictive distribution is an additional modeling assumption, not a consequence of the Lipschitz bound, and must therefore be specified and reported separately.

If no predictive distribution is available, favor candidates whose neighborhoods contain substantial ambiguous probability mass. Following the geometric proxy approach, define the current envelope width and the corresponding search radius by

$$w_n(u) = g_n^U(u) - g_n^L(u), \; r_n(u) = \frac{\kappa \, w_n(u)}{L},$$

and use the geometric score

$$\alpha_{\text{geo}}(u) = P_X \left( \mathcal{A}_n \cap B\left(u, r_n(u)\right) \right),$$

where

$$\mathcal{A}_n = \{ \boldsymbol{x} : g_n^L(\boldsymbol{x}) \leq 0 < g_n^U(\boldsymbol{x}) \}$$

is the current ambiguity region and $\kappa$ is a tuning parameter. This score favors locations whose neighborhoods contain substantial unresolved probability mass.

The choice $\kappa \leq 1/2$ has a direct justification. An exact anchor at $u$ introduces the additional Lipschitz enclosure $[\, g^*(u) - L \parallel \boldsymbol{x} - u \parallel, g^*(u) + L \parallel \boldsymbol{x} - u \parallel \,]$. Intersecting this enclosure with the existing envelopes gives an updated width $w_{n+1}^{(u)}(\boldsymbol{x})$ satisfying

$$w_{n+1}^{(u)}(\boldsymbol{x}) \leq \min\{ w_n(\boldsymbol{x}), \, 2L \parallel \boldsymbol{x} - u \parallel \}.$$

Consequently, for every $\boldsymbol{x} \in B\left(u, r_n(u)\right)$,

$$w_{n+1}^{(u)}(\boldsymbol{x}) \leq 2\kappa \, w_n(u) \leq w_n(u), \; \kappa \leq \frac{1}{2}.$$

Thus the selected radius bounds the updated envelope width within the neighborhood by the current width at the candidate location, but it does not guarantee that every point in the neighborhood becomes classified as failed or safe. The geometric score is therefore a heuristic for directing refinement toward regions of substantial unresolved probability mass, not an estimate of the actual reduction in $M_{\mathcal{A}}$; its effectiveness is assessed by the actual ambiguity-mass reduction after each anchor evaluation. The implementation uses $\kappa = 1/2$.

Anchor placement is a sequential design problem — the defining feature of active learning — but the acquisition rule is distinct from the certificate. For any anchor set $\{u_1, \ldots, u_m\}$, whether selected adaptively, in batches, by an optimizer, or at random, the certificate of Section 3.4.1 remains valid, provided each anchor response is exact or validly enclosed and the global Lipschitz bound is justified. The intersection of the resulting enclosures is order-independent and monotone: adding an anchor can shrink the ambiguity region but cannot enlarge it. Placement therefore affects only the efficiency of refinement, not the validity of the guarantee; acquisition is an efficiency device, not a source of structural information.

The geometric score requires only the current envelopes and a probe sample from the input distribution, with no additional evaluations of $g^*$. A surrogate may generate or pre-screen candidates but is not required by the criterion itself; in the exact-response setting, each new anchor costs one value $g^*(u_i)$. In the implementation, candidates are drawn from the current ambiguity

region — an algorithmic choice, not a requirement, since the score already favors candidates whose neighborhoods overlap $\mathcal{A}_n$.

For illustrative purpose, the numerical example Case 1 solved by the proposed approach (implements alternative B, since no predictive distribution is available; alternative A is retained for settings where one is supplied). Fig 3 shows ambiguity-based anchoring under the Lipschitz certificate. Ambiguity-driven anchoring reduced the probability enclosure from $[0, 0.93846]$ to $[6.52 \times 10^{-6}, 5.65 \times 10^{-5}]$ using 937 anchors, achieving the prescribed ambiguity threshold. As anchors are added near the current ambiguity region, the ambiguity mass $M_{\mathcal{A}}^{(n)}$ decreases and the certified interval contracts while remaining valid at every step; the minimum-separation filter prevents clustering. The final interval contains the independent Monte Carlo reference. As formerly discussed, validity depends only on the Lipschitz certificate and anchor enclosures, not on the acquisition function, candidate set, or separation distance.

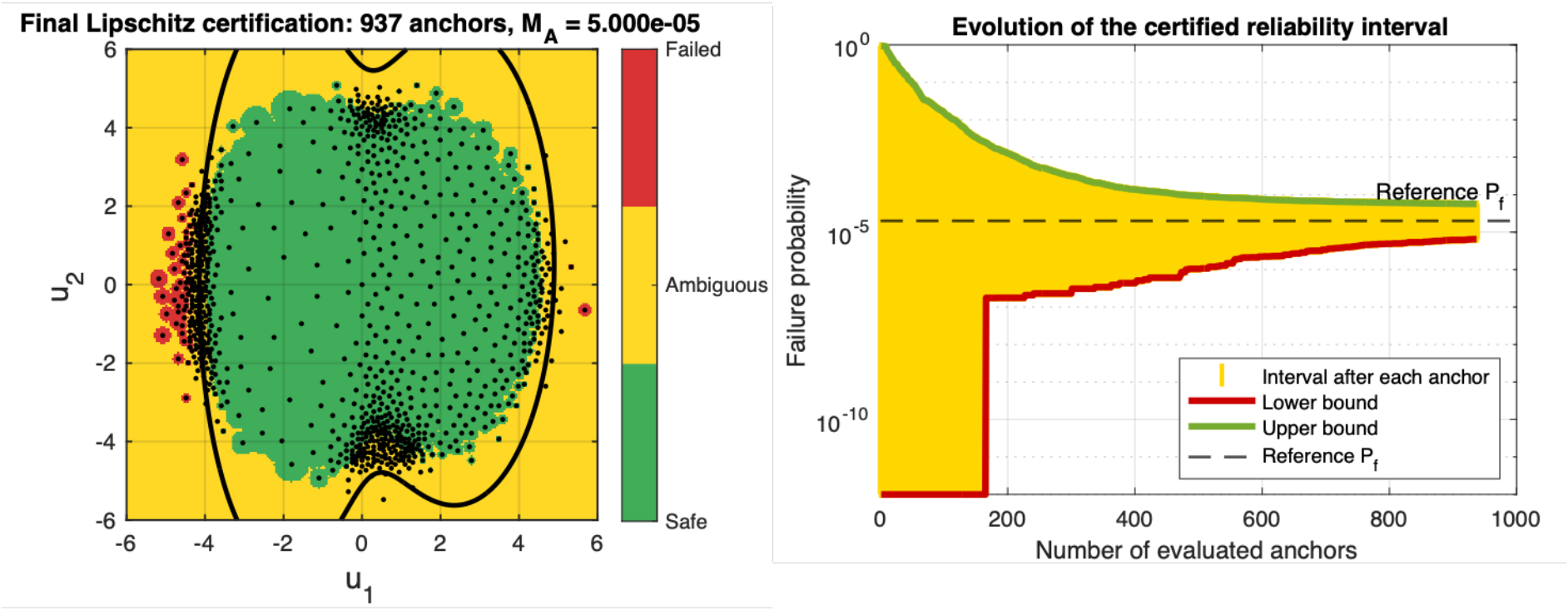

Fig. 3. Active ambiguity-based anchoring for refining guaranteed failure-probability bounds, with a Lipschitz certificate as the structural input.

**Remark 3.1.** The Lipschitz construction above is just an instance of a framework-level principle; incorporating valid anchor information $\mathcal{D}$ restricts the initial admissible class $\mathcal{G}_0$ to a refined class $\mathcal{G}_{\mathcal{D}} \subseteq \mathcal{G}_0$, and the corresponding envelopes are then derived from the mechanism in use. This principle applies to any certified class for which additional anchor information can be incorporated into its defining constraints (e.g., the Taylor-remainder counterpart is developed in Section 4.2, and the RKHS class of Section 4.3 admits the same reading, with each exact evaluation adding an interpolation constraint). The general principle explains why the certificate remains valid for any anchor set: the class only narrows, so the enclosure can only shrink. What is mechanism-specific is the local width function $W_z(r)$ and hence, the resolution scale and acquisition score. These are discussed in Section 4.2 using numerical examples.

## 4. A library of certified constructions

In this section, we use the certification mechanisms presented in Section 3 to develop a library of certified approaches that practitioners can apply in reliability analysis. The library spans a wide range of available knowledge, from full knowledge of the performance function to the absence of structural knowledge beyond a finite set of input–output observations, for which the probabilistic mechanisms of Sections 3.2.5–3.2.6 provide coverage guarantees. Between these extremes, we present constructions that exploit different forms of partial knowledge (Sections 3.2.1–3.2.4). Each approach is described in terms of its admissible class, computable surrogate or predictor, associated certificate, resulting reliability interval, and epistemic level.

The library is intended to provide straightforward and representative constructions rather than an exhaustive catalogue. Its scope is necessarily limited by the space available in this paper, and it can be extended in future studies as additional forms of justified evidence and certification approaches are developed.

## 4.1 Exact/Explicit analytical functions ($B(x) \equiv 0$)

The ideal case occurs when the performance function has a closed-form expression and can be evaluated exactly. The admissible class and surrogate reduce to:

$$\mathcal{G}_{\text{exact}} = \{g^*\},\ g_n(x) = g^*(x) \quad \forall x.$$

The error is zero everywhere, and the certificate is Level T, since $B(x) \equiv 0$. The certified interval collapses to a point $P_f \in [P_f,\ P_f]$. In this case, Monte Carlo simulation is not merely justified; it is optimal, as the certificate provides zero ambiguity.

**Remark 4.1.** In the reliability literature, Monte Carlo simulation is often dismissed as impractical for rare events due to computational cost. This concern is valid when each performance evaluation requires an expensive simulation. However, for explicit performance functions (closed-form expressions), this argument no longer holds. A modern computer can evaluate a simple explicit LSF $10^7$ times in seconds; automated code generation tools can further streamline implementation. Consequently, for explicit LSFs, Monte Carlo simulation should be the default method.

## 4.2 Anchor-based Taylor certification

Let $g_n$ be a computable $C^2$ surrogate, for example the FORM or SORM approximation of Part I, Section 5, and let $e = g^* - g_n$ be the discrepancy. Choose anchors $x_1, \ldots, x_m$ and closed balls $\mathcal{B}_i = \{x: \| x - x_i \| \leq \rho_i\}$. At each anchor the analyst obtains the discrepancy value $e_i = e(x_i)$ and gradient $a_i = \nabla e(x_i)$, which require $g^*(x_i)$ and $\nabla g^*(x_i)$, and a curvature bound

$$H_i \geq \sup_{x \in \mathcal{B}_i} \| \nabla^2 e(x) \|_{\text{op}},$$

which requires knowledge of the second derivatives of $g^*$ on $\mathcal{B}_i$. Assume $e \in C^2(\mathcal{B}_i)$. Because $\mathcal{B}_i$ is convex, Taylor's theorem with Lagrange remainder gives, for every $x \in \mathcal{B}_i$ and some $\xi$ on the segment $[x_i, x]$,

$$e(x) = e_i + a_i^{\mathsf{T}}(x - x_i) + \frac{1}{2}(x - x_i)^{\mathsf{T}} \nabla^2 e(\xi)(x - x_i).$$

With the first-order approximation $j_i(x) = e_i + a_i^{\mathsf{T}}(x - x_i)$, this yields the certificate symmetric about $g_n$,

$$| g^*(x) - g_n(x) | \leq B_i^{\text{sym}}(x) = | j_i(x) | + \frac{1}{2} H_i \| x - x_i \|^2,\ x \in \mathcal{B}_i.$$

For $x_i = x^*$, $g_n = \tilde{g}_{\text{FORM}}$, $e_i = 0$, $a_i = 0$ and $H_i = L_2$, this reduces to the certified FORM certificate of Part I, Section 5. The reduction holds because the FORM linearisation matches the value and gradient of $g^*$ at the design point, so $e(x^*) = 0$ and $\nabla e(x^*) = 0$.

### 4.2.1 Anchor-based second-order Taylor certification

The interval above is centred at $g_n$, which discards the information in the anchor data. By Taylor's theorem, $| e(x) - j_i(x) | \leq \frac{1}{2} H_i \| x - x_i \|^2$ on $\mathcal{B}_i$, and the bound is attained within the single-anchor class: the functions

$$e_{\pm}(x) = j_i(x) \pm \frac{1}{2} H_i \| x - x_i \|^2$$

have Hessian $\pm H_i I$, whose operator norm is $H_i$, and they attain the upper and lower envelopes at every $x \in \mathcal{B}_i$ simultaneously. With the centre moved to $g_n + j_i$, the sharp certificate is

$$B_i^c(x) = \frac{1}{2} H_i \parallel x - x_i \parallel^2,$$

which is never larger than $B_i^{\mathrm{sym}}(x) = \mid j_i \mid + \frac{1}{2} H_i \parallel x - x_i \parallel^2$ and strictly smaller wherever $j_i(x) \neq 0$. The form $B_i^{\mathrm{sym}}$ is the tightest certificate symmetric about $g_n$, but by the minimax-midpoint result of Part I (Theorem 3.2), the optimal centre is the midpoint of the admissible range, here $g_n + j_i$.

Now, define the active-anchor set at $x$ by $I(x) = \{i: x \in \mathcal{B}_i\}$. For nonempty $I(x)$,

$$\ell(x) = \max_{i \in I(x)} [g_n(x) + j_i(x) - B_i^c(x)], \; u(x) = \min_{i \in I(x)} [g_n(x) + j_i(x) + B_i^c(x)].$$

The intersection is $[\ell(x), u(x)]$, with midpoint and radius

$$g_{\mathrm{new}}(x) = \frac{1}{2}\big(\ell(x) + u(x)\big), \; B_{\mathrm{new}}(x) = \frac{1}{2}\big(u(x) - \ell(x)\big).$$

The intersection is valid because every local enclosure contains $g^*(x)$. It need not equal the exact pointwise range of the joint admissible class — the functions that satisfy all anchor data and curvature bounds at once — so sharpness is claimed only for a single anchor. Outside $D = \bigcup_i \mathcal{B}_i$ the certificate is $B = +\infty$, so by convention C2, $M_A \geq P_X(X \notin D)$. With Gaussian inputs and few anchors this term can dominate the interval width, and the radii $\rho_i$ should be chosen with it in view.

If the anchor data are enclosed rather than exact, $\mid e_i - \hat{e}_i \mid \leq \varepsilon_{e,i}$ and $\parallel a_i - \hat{a}_i \parallel \leq \varepsilon_{a,i}$, build the approximation $\hat{\jmath}_i$ from $\hat{e}_i$ and $\hat{a}_i$ and use the centred certificate

$$B_i^c(x) = \varepsilon_{e,i} + \varepsilon_{a,i} \parallel x - x_i \parallel + \frac{1}{2} H_i \parallel x - x_i \parallel^2,$$

which follows from the triangle and Cauchy–Schwarz inequalities.

The epistemic level of the resulting certificate is determined by the weakest justification among all quantities required to establish it. Level T applies when the anchor data and derivative bounds are established analytically. Level V applies when the required quantities are obtained through deterministic, independently verifiable numerical enclosures. Level C applies when any required quantity is assumed rather than independently justified. When the required quantities are established probabilistically, the corresponding probabilistic guarantee is reported at Level S. Thus, validation of a curvature bound alone does not establish Level V if the anchor data remain unvalidated.

### 4.2.2 Anchor-based third-order Taylor certification

Assume $e = g^* - g_n \in C^3(\mathcal{B}_i)$, so both the true performance function and the surrogate have the required third-order regularity on each ball. Let $h = x - x_i$ and

$$J_i(x) = e_i + a_i^\top h + \frac{1}{2} h^\top \nabla^2 e(x_i) h$$

be the second-order approximation of $e$, with $\nabla^2 e(x_i)$ the anchor Hessian. For a symmetric trilinear form on $\mathbb{R}^d$, the norm $\max_{\|v\|=1} \mid D^3 e[v, v, v] \mid$ equals the norm of the trilinear form (Banach's theorem), so $L_3^{(i)}$ defined by

$$L_3^{(i)} \geq \sup_{x \in \mathcal{B}_i} \max_{\|v\|=1} \mid D^3 e(x)[v, v, v] \mid$$

is the quantity used in Part I, Section 5. Taylor's theorem with Lagrange remainder gives

$$\mid g^*(x) - g_n(x) \mid \leq B_i^{\mathrm{sym}}(x) = \mid J_i(x) \mid + \frac{1}{6} L_3^{(i)} \parallel x - x_i \parallel^3, \; x \in \mathcal{B}_i.$$

The bound is the exact supremum at each fixed $x$: with $v = (x - x_i)/\parallel x - x_i \parallel$, the function

$$e_{\pm}(y) = J_i(y) \pm \frac{1}{6} L_3^{(i)} \left( v^{\mathsf{T}}(y - x_i) \right)^3$$

has third-derivative norm $L_3^{(i)}$ and attains the upper or lower endpoint at that $x$. Unlike the second-order extremizers, these third-order extremizers depend on the direction $v$, so they establish pointwise sharpness, not simultaneous attainment of the upper or lower envelope at every point in the ball by one fixed extremizing function. The construction is therefore pointwise, not simultaneous.

The centred certificate about $g_n + J_i$ is

$$B_i^c(x) = \frac{1}{6} L_3^{(i)} \parallel x - x_i \parallel^3,$$

and the form symmetric about $g_n$ is $B_i^{\text{sym}}(x) = | J_i(x) | + \frac{1}{6} L_3^{(i)} \parallel x - x_i \parallel^3$. Overlapping balls are combined by the intersection defined in Section 4.2.1, with $B_i^c$ replaced by the third-order expression.

The third-order construction uses the anchor Hessian $A_i = \nabla^2 e(x_i)$ in addition to $e_i$ and $a_i$, so the inexact-data treatment of Section 4.2.1 must be extended. Suppose $\parallel A_i - \hat{A}_i \parallel_{\text{op}} \leq \varepsilon_{A,i}$.

Construct the estimated second-order approximation

$$\hat{J}_i(x) = \hat{e}_i + \hat{a}_i^{\mathsf{T}} h + \frac{1}{2} h^{\mathsf{T}} \hat{A}_i h.$$

The centred third-order certificate is then

$$B_i^{T3}(x) = \varepsilon_{e,i} + \varepsilon_{a,i} \parallel h \parallel + \frac{1}{2} \varepsilon_{A,i} \parallel h \parallel^2 + \frac{1}{6} L_3^{(i)} \parallel h \parallel^3,$$

which follows from the Taylor remainder and the triangle inequality. Enclosed anchor data keep the level of their enclosure; unenclosed numerical values are Level C; statistically estimated values are Level S.

For $x_i = x^*$, $e_i = 0$, $a_i = 0$, $\nabla^2 e(x_i) = H$, $L_3^{(i)} = L_3$, this reduces to the certified SORM certificate of Part I, Section 5. The reduction holds for the same reason as in 4.2.1: the SORM quadratic matches the value, gradient and Hessian of $g^*$ at the design point, so the first three terms of the discrepancy vanish. Since the SORM surrogate is quadratic, its third derivative vanishes, and $L_3$ reduces to a bound on the third derivatives of $g^*$.

### 4.2.3 Active ambiguity-based anchoring for Taylor certification

The general placement principles of ambiguity-based anchoring are those of Section 3.4.2. Only the resolution scale and acquisition criterion differ for Taylor certificates. In practice, sequential anchor placement closely resembles active learning (i.e., the next evaluation point is chosen from information supplied by previous evaluations). Conceptually, however, the two differ. In active learning the acquisition rule is part of the learning procedure and shapes the resulting model; here the acquisition rule is only an efficiency device — the certificate is valid for any anchor set, and acquisition is not a source of structural information (Section 3.4.2).

For an exact anchor approximation, an anchor at $z$ generates a second-order local enclosure of full width

$$w_{\text{loc}}(x; z) = H_z \parallel x - z \parallel^2,$$

where $H_z$ is a valid Hessian-discrepancy bound over the anchor ball. With an enclosed, inexact anchor data, the full width becomes $2\varepsilon_{e,z} + 2\varepsilon_{a,z} \parallel x - z \parallel + H_z \parallel x - z \parallel^2$ (Section 4.2.1). When $H_z$ is radius-independent and $w_n(z)$ is finite, the resolution scale is

$$r_n(z) = \sqrt{\frac{w_n(z)}{H_z}}, \; w_n(z) = U_n(z) - L_n(z).$$

Within this radius the new local width is no greater than the current width at the candidate location. This is a resolution scale, not a guarantee of strict reduction at every point of the ball (since $w_n$ varies across it), and not necessarily the trial radius used by the acquisition algorithm, which is specified below. When $H$ depends on the ball radius, the radius is implicit: $H(z,r)\, r^2 \leq w_n(z)$. The quadratic dependence on distance gives a sharper coverage–precision trade-off than the linear Lipschitz case.

The exact residual and gradient discrepancy at a candidate are unknown before evaluation, so the actual local enclosure cannot be computed in advance. The implementation uses the midpoint

$$m_n(x) = \frac{1}{2}[L_n(x) + U_n(x)]$$

as a proxy for the centre of the prospective enclosure, and predicts

$$\hat{\mathcal{I}}_{z,\rho}(x) = \left[\hat{L}_{z,\rho}(x), \hat{U}_{z,\rho}(x)\right] = \left[m_n(x) - \frac{1}{2}H_z(\rho) \parallel x - z \parallel^2,\; m_n(x) + \frac{1}{2}H_z(\rho) \parallel x - z \parallel^2\right].$$

The acquisition score is the mass of currently ambiguous probe points in $B(z,\rho)$ that this predicted interval classifies as certainly failed or certainly safe: for a scalar performance function, a point is counted as resolved when

$$\hat{U}_{z,\rho}(x) \leq 0 \text{ or } \hat{L}_{z,\rho}(x) > 0.$$

The score is a heuristic proxy for the prospective reduction in ambiguity mass; the actual reduction is known only after the anchor is evaluated.

In the implementation, candidates come from a chi-radial pool within $D_R$, subject to a minimum-separation constraint; trial radii are chosen from a grid of fractions of the chi-tail radius $R$, with $B(z,\rho) \subset D_R$; and the score is computed from ambiguous probe points inside $B(z,\rho)$. Candidate centres are therefore not restricted to the ambiguity region, although the score favors centres whose neighborhoods contain substantial unresolved mass.

For an exact anchor data, the third-order local enclosure has full width

$$w_{\text{loc}}^{(3)}(x; z) = \frac{1}{3}L_3^{(z)} \parallel x - z \parallel^3,$$

giving, when $L_3$ is radius-independent and $w_n(z)$ is finite,

$$r_n^{(3)}(z) = \left(\frac{3\, w_n(z)}{L_3^{(z)}}\right)^{1/3}.$$

The two certificates therefore have different spatial resolution rates; the implementation uses the second-order construction.

### 4.2.4 Generalization to other surrogate models and anchor-based mechanisms

The anchor-based Taylor certification developed above is not restricted to FORM/SORM. For second- and third-order Taylor certification, any sufficiently differentiable surrogate $g_n$ can be used, provided that the anchor information and the required derivative bounds are available. For second-order certification, the essential requirement is a valid bound

$$H_i \geq \sup_{x \in \mathcal{B}_i} \left\| \nabla^2 g^*(x) - \nabla^2 g_n(x) \right\|_{\text{op}}.$$

The Lipschitz mechanism of Section 3.4, by contrast, requires no differentiability and no surrogate: a justified global Lipschitz constant and valid function-value anchors suffice. Thus, for Taylor-based mechanisms, the surrogate determines the approximation, whereas the anchor information and discrepancy bounds establish the certificate. The Lipschitz mechanism requires no surrogate; its envelopes follow directly from the anchor values and the global Lipschitz bound. The implementation illustrates this generality through five surrogate models: linear and quadratic polynomial chaos expansions [41], the first-order Taylor expansion about the origin, Kriging with a squared-exponential (SE) kernel [5], and a Wendland $\phi_{3,1}$ radial-basis interpolant [42]. They are alternative choices of the base model within the same second-order Taylor certification mechanism (not five different certification methods). Table 4 lists them together with the construction of the discrepancy bound. Here $\nabla^2 g_n$ denotes the surrogate Hessian and $H_i$ is a bound on the Hessian discrepancy over the anchor ball $\mathcal{B}_i = \{x: \| x - x_i \| \leq \rho_i\}$.

Table 4. Surrogate models as alternative base models within the second-order Taylor certification mechanism.

| **Base model** | $\nabla^2 g_n$ | **Construction of** $H_i$ |
| --- | --- | --- |
| Linear PCE | Zero | $\sup_{\mathcal{B}_i} \Vert \nabla^2 g^* \Vert_{\mathrm{op}}$ |
| Quadratic PCE | Constant | $\sup_{\mathcal{B}_i} \Vert \nabla^2 g^* - \nabla^2 g_n \Vert_{\mathrm{op}}$ |
| Taylor at origin | Zero | $\sup_{\mathcal{B}_i} \Vert \nabla^2 g^* \Vert_{\mathrm{op}}$ |
| Kriging, SE kernel | Nonconstant | $\sup_{\mathcal{B}_i} \Vert \nabla^2 g^* \Vert_{\mathrm{op}} + C_{\mathrm{SE}} \Vert g_n \Vert_{\mathcal{H}_k}$ |
| Wendland RBF | Nonconstant | $\sup_{\mathcal{B}_i} \Vert \nabla^2 g^* \Vert_{\mathrm{op}} + C_{\mathrm{W}} \Vert \boldsymbol{w} \Vert_1$ |

The constants $C_{\mathrm{SE}} = \frac{\sigma_f \sqrt{d(d+2)}}{\ell^2}$ and $C_{\mathrm{W}} = \frac{20\,\sigma_f^2}{\ell^2}$ convert, respectively, the RKHS norm $\| g_n \|_{\mathcal{H}_k}$ and the coefficient $\ell_1$-norm $\| \boldsymbol{w} \|_1$ into global bounds on the surrogate Hessian $\| \nabla^2 g_n \|_{\mathrm{op}}$; $\ell$ and $\sigma_f^2$ are the kernel length-scale and variance parameters. The bounds use the triangle inequality $\| \nabla^2 g^* - \nabla^2 g_n \|_{\mathrm{op}} \leq \| \nabla^2 g^* \|_{\mathrm{op}} + \| \nabla^2 g_n \|_{\mathrm{op}}$. For quadratic PCE, the constant surrogate Hessian permits a direct bound on the difference, which is sharper than the triangle-inequality bound when available. In every row the true-Hessian term must account for the variation of $\nabla^2 g^*$ over the entire anchor ball, not only at its centre; a centre evaluation alone is never sufficient when the Hessian varies across the ball.

The same anchor-placement principle can be used with different certification mechanisms, provided each supplies a valid local enclosure. Let $W_z(r)$ denote the full width of the local enclosure at distance $r$ from an anchor $z$. A natural resolution radius is the largest radius for which this width does not exceed the current envelope width $w_n(z) = U_n(z) - L_n(z)$:

$$r_n(z) = \sup\{r \geq 0: W_z(r) \leq w_n(z)\},$$

subject to the admissible input domain and finite $w_n(z)$. For the three mechanisms considered here,

$$
\begin{array}{cc}
\text{Lipschitz:} & W_z(r) = 2Lr, \\
\text{Second-order Taylor:} & W_z(r) = H_z r^2, \\
\text{Third-order Taylor:} & W_z(r) = \frac{1}{3} L_3^{(z)} r^3.
\end{array}
$$

Each entry is the full symmetric width about the anchor. The corresponding resolution radii are

$$
r_n(z) = \begin{cases}
\dfrac{w_n(z)}{2L}, & \text{Lipschitz,} \\
\sqrt{\dfrac{w_n(z)}{H_z}}, & \text{second-order Taylor,} \\
\left(\dfrac{3w_n(z)}{L_3^{(z)}}\right)^{1/3}, & \text{third-order Taylor.}
\end{cases}
$$

Thus, the local width grows linearly, quadratically, or cubically with distance from the anchor. When a derivative bound depends on the selected ball radius $\rho$, the local width is written $W_{z,\rho}(s)$ — for second-order Taylor, $W_{z,\rho}(s) = H_z(\rho)s^2$ — and the resolution radius is determined implicitly by the same inequality.

Before evaluating a candidate anchor $z$, its exact residual and gradient discrepancy are unknown, so the centre of the prospective local enclosure cannot be computed. The current interval midpoint

$$m_n(x) = \frac{1}{2}[L_n(x) + U_n(x)]$$

is used as a proxy for that centre, giving the predicted interval

$$\hat{\mathcal{I}}_{z,\rho}(x) = \left[m_n(x) - \frac{1}{2}W_{z,\rho}(\| x - z \|), m_n(x) + \frac{1}{2}W_{z,\rho}(\| x - z \|)\right],$$

where $W_{z,\rho}$ reduces to $W_z$ when the derivative bound is radius-independent. The acquisition score measures the probability mass of currently ambiguous probe points within the candidate ball that this predicted interval would classify as certainly failed or certainly safe. This is a heuristic for selecting informative anchors, not a certificate or a guarantee of the actual reduction in ambiguity mass. For nonsymmetric local enclosures, their respective lower and upper bounds are used instead of the width alone.

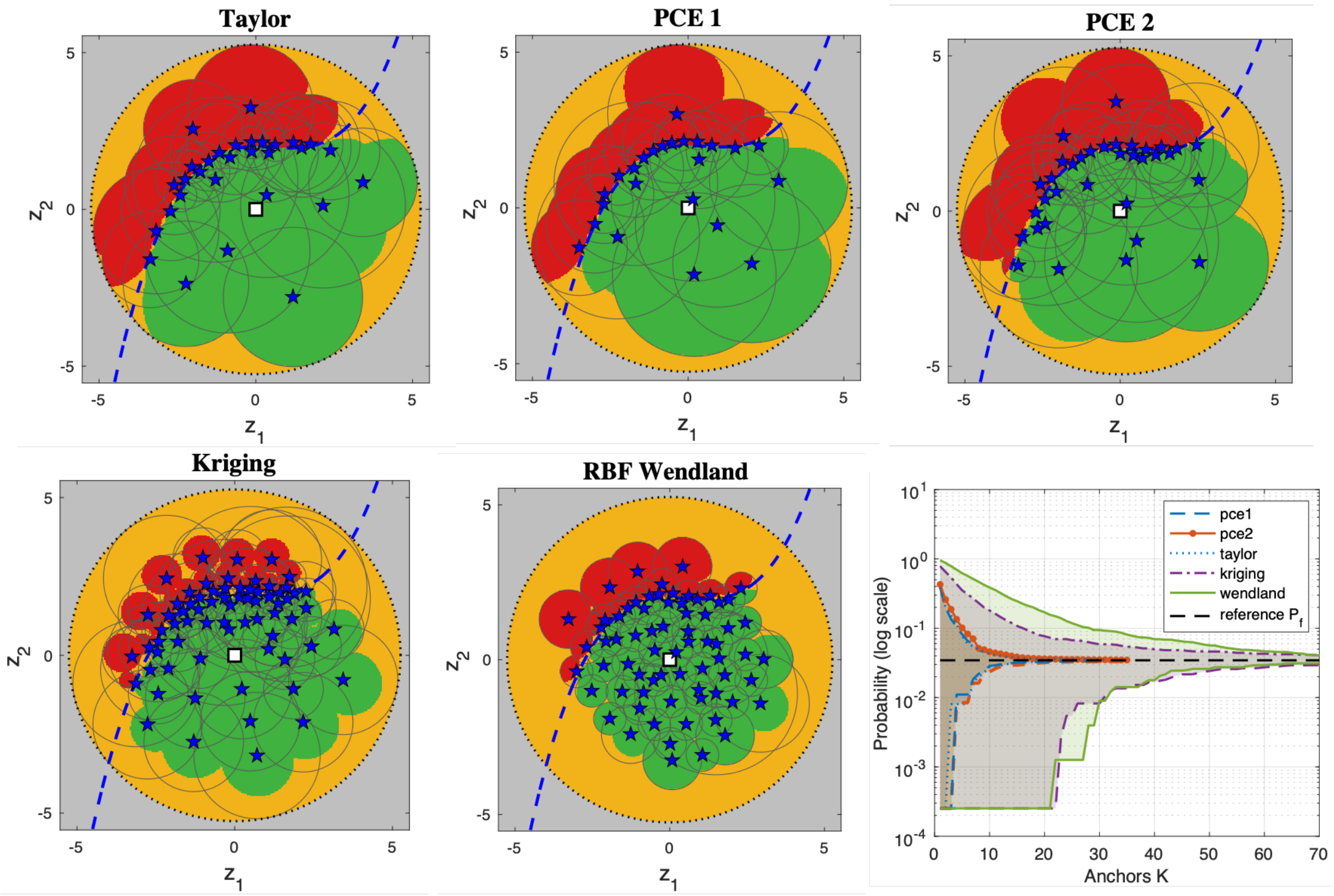

Fig 4. Second-order anchor-based Taylor certification for different surrogate approaches: Certified convergence and anchoring for the cubic example (Part I).

As shown in Fig 4, for the solved problem Example 3 of Part I, all five surrogates produced deterministic certificates whose probability brackets contain the reference $P_f = 3.44 \times 10^{-2}$, PCE1, PCE2 and Taylor met the convergence criterion in 25–35 anchors, while Kriging and Wendland reached the 71-anchor budget.

The same placement principle can be extended to other mechanisms in Section 3.2, including residual/stability and energy-based certification, whenever they provide local enclosures whose widths can be evaluated as a function of distance from an anchor; the extension is conditional on such local enclosures being available, and not a claim that those mechanisms share the radial width formulas above. The particular enclosure determines the resolution scale and acquisition score; the underlying certification mechanism determines validity.

## 4.3 Smoothness-based kernel surrogates (RKHS and Gaussian processes)

The Taylor mechanism of Section 4.2 certifies through local derivative bounds at anchor locations. A complementary certification mechanism uses a global smoothness class instead: if the true performance function belongs to the Reproducing Kernel Hilbert Space (RKHS) [2], [3], [4] $\mathcal{H}_k$ induced by a positive-definite kernel $k$, with an independently justified norm bound $\| g^* \|_{\mathcal{H}_k} \leq R$, then finitely many exact evaluations $g^*(x_i) = y_i$ confine $g^*$ at every point to an explicitly computable envelope. The RKHS thus provides a deterministic certificate for any smoothness class that can be encoded by a kernel.

The distinction from Section 4.2 is in the structural knowledge. In the Taylor mechanism the knowledge is local — a bound on the second or third derivative of the discrepancy $g^* - g_n$ over each anchor ball. Here the knowledge is global — a bound on the RKHS norm of $g^*$ itself, over the whole input domain, in the class encoded by $k$. The RKHS certificate therefore requires only function values at anchors, not derivatives, and its validity extends to the entire domain without a ballwise coverage restriction.

The subsections below formulate the RKHS admissible class, derive the sharp certificate for noiseless kernel interpolation, and explain the relationship with Gaussian-process (GP) regression and the noisy-data case.

### 4.3.1 RKHS admissible class

Let $\mathcal{X} \subseteq \mathbb{R}^d$ denote the input domain, and let $k: \mathcal{X} \times \mathcal{X} \to \mathbb{R}$ be a positive semi-definite kernel. The associated reproducing kernel Hilbert space is denoted by $\mathcal{H}_k$. This space has a special property: evaluating a function at any point is a continuous linear operation. It means that if two functions in $\mathcal{H}_k$ are close in the RKHS norm, their values at any point are close. This is precisely what we need for certification. Its defining reproducing property is [2], [3]

$$f(x) = \langle f, k(\cdot, x) \rangle_{\mathcal{H}_k}, \; f \in \mathcal{H}_k.$$

The RKHS norm $\| f \|_{\mathcal{H}_k}$ measures the complexity of a function relative to the kernel. However, it does not give a universal measure of smoothness—its meaning depends on the kernel, its parameters, the domain, and the function space. Also, ordinary differentiability does not guarantee membership in an RKHS (a function can be differentiable without having a finite RKHS norm).

Two commonly used kernel families are the squared-exponential kernel [4]

$$k(x, y) = \sigma_f^2 \exp\left(-\frac{\|x-y\|^2}{2\ell^2}\right),$$

and the Matérn family,

$$k_\nu(x, y) = \sigma_f^2 \frac{2^{1-\nu}}{\Gamma(\nu)} \left(\frac{\sqrt{2\nu}\|x-y\|}{\ell}\right)^\nu K_\nu\left(\frac{\sqrt{2\nu}\|x-y\|}{\ell}\right),$$

where $\sigma_f > 0$ is a scale parameter, $\ell > 0$ is a length scale, $\nu > 0$ controls the regularity of the kernel, $\Gamma(\cdot)$ is the Gamma function, and $K_\nu(\cdot)$ is the modified Bessel function of the second kind [3], [4].

The squared-exponential kernel is infinitely differentiable, whereas the Matérn family provides a tunable finite-regularity class. The precise regularity of functions associated with a Matérn RKHS depends on $\nu$, the spatial dimension, and the domain.

For the present certification framework, the following knowledge is required.

**1. RKHS membership.** The true performance function satisfies $g^* \in \mathcal{H}_k$—that is, the kernel defines a family of functions with a common smoothness pattern, and the true function must be one of these functions.

**2. Norm bound.** There exists a known constant $R > 0$ such that $\| g^* \|_{\mathcal{H}_k} \leq R$. Such a bound must be obtained from an explicit analytical, numerical, or conservative engineering argument that bounds the RKHS norm.

**3. Exact observations.** Suppose that noiseless evaluations of the true performance function are available at $n$ distinct points,

$$g^*(x_i) = y_i, \; i = 1, \ldots, n.$$

If the observations are noisy, the sharp certificate presented in this section does not apply directly. See Section 3.3.5 for the noisy data case.

The corresponding admissible class is therefore

$$\mathcal{G}_{\text{RKHS}} = \{ f \in \mathcal{H}_k : \| f \|_{\mathcal{H}_k} \leq R, f(x_i) = y_i, i = 1, \ldots, n \}.$$

This class contains all functions that are: 1) Belonging to the RKHS $\mathcal{H}_k$, 2) Not too complex (norm $\leq R$), and 3) Consistent with the observed data. The true function $g^*$ is guaranteed to be in this class by our assumptions.

### 4.3.2 The surrogate selection

Given the observations, we need a computable surrogate $g_n$. The natural choice is the simplest function in the admissible class that matches all observations:

$$g_n = \arg\min_{f \in \mathcal{H}_k} \{ \| f \|_{\mathcal{H}_k} : f(x_i) = y_i, i = 1, \ldots, n \}$$

This is the minimum-norm interpolant which is the smoothest possible function that passes through all data points [3]. It has two main properties: Explicit Representation and Orthogonality.

The minimizer is an explicit linear combination of kernel functions centered at the training points:

$$g_n(x) = \sum_{i=1}^{n} \alpha_i \, k(x, x_i)$$

where the coefficients $\alpha = (\alpha_1, \ldots, \alpha_n)^T$ solve the linear system $K\alpha = y, \; K_{ij} = k(x_i, x_j)$. Assume the interpolation matrix $K$ is nonsingular (e.g., the kernel is strictly positive definite and the are distinct).

The error $g^* - g_n$ is orthogonal to the subspace spanned by the kernel functions centered at the training points $g^* - g_n \perp V_n$ where $V_n = \text{span}\{k(\cdot, x_i) : i = 1, \ldots, n\}$ [2], [3]. The minimum-norm interpolant is the minimum-RKHS-norm interpolant consistent with the observations given the data and smoothness assumptions. It is as simple as possible while matching all observations. The remaining uncertainty is what we cannot know from the data alone.

### 4.3.3 RKHS power function

The RKHS power function is the key to quantifying the remaining uncertainty and measures how well the point $x$ is covered by the training points in the RKHS geometry.

Define $\boldsymbol{k}_n(x) = [k(x_1, x), \ldots, k(x_n, x)]^T$. The RKHS power function is

$$P_n^2(x) = k(x, x) - \boldsymbol{k}_n(x)^T K^{-1} \boldsymbol{k}_n(x).$$

Equivalently, $P_n(x) = \| k(\cdot, x) - \Pi_{V_n} k(\cdot, x) \|_{\mathcal{H}_k}$ [2], [3]. It depends only on the kernel and the locations of the training points (not on the observed response values).

For an exact interpolation design, $P_n(x_i) = 0, \; i = 1, \ldots, n.$ Moreover, if additional observations are added so that $V_n \subseteq V_{n+1}$, then orthogonal projection onto the larger space cannot increase the residual norm (i.e., that more data reduces uncertainty). Hence, $P_{n+1}(x) \leq P_n(x)$ for every $x \in \mathcal{X}$.

### 4.3.4 The RKHS certificate

Following the preceding construction, we can derive a sharp certificate by the proposed framework. Because $g_n = \Pi_{V_n} g^*$, we have $g^* - g_n \perp V_n$. Using the reproducing property,

$$g^*(x) - g_n(x) = \langle g^* - g_n, k(\cdot, x) \rangle_{\mathcal{H}_k}.$$

Since $g^* - g_n$ is orthogonal to $V_n$, $g^*(x) - g_n(x) = \left\langle g^* - g_n, k(\cdot, x) - \Pi_{V_n} k(\cdot, x) \right\rangle_{\mathcal{H}_k}$. Applying the Cauchy-Schwarz inequality gives

$$| g^*(x) - g_n(x) | \leq \| g^* - g_n \|_{\mathcal{H}_k} \, P_n(x).$$

The projection property also gives $\| g^* \|_{\mathcal{H}_k}^2 = \| g_n \|_{\mathcal{H}_k}^2 + \| g^* - g_n \|_{\mathcal{H}_k}^2$. Therefore,

$$\| g^* - g_n \|_{\mathcal{H}_k}^2 = \| g^* \|_{\mathcal{H}_k}^2 - \| g_n \|_{\mathcal{H}_k}^2.$$

Since $\| g^* \|_{\mathcal{H}_k} \leq R$, we obtain

$$\| g^* - g_n \|_{\mathcal{H}_k} \leq \sqrt{R^2 - \| g_n \|_{\mathcal{H}_k}^2}.$$

Consequently, $| g^*(x) - g_n(x) | \leq B_{\text{RKHS}}(x)$ with $B_{\text{RKHS}}(x) = P_n(x) \sqrt{R^2 - \| g_n \|_{\mathcal{H}_k}^2}$.

This is the deterministic RKHS certificate that can be used for a guaranteed reliability analysis.

For the kernel expansion, $g_n(x) = \sum_{i=1}^{n} \alpha_i \, k(x, x_i)$, the RKHS norm is $\| g_n \|_{\mathcal{H}_k}^2 = \alpha^T K \alpha$. Therefore,

$$B_{\text{RKHS}}(x) = P_n(x) \sqrt{R^2 - \alpha^T K \alpha}.$$

In this certificate, the $P_n(x)$ quantifies how strongly the interpolation points constrain the function at $x$, and $R^2 - \| g_n \|_{\mathcal{H}_k}^2$ quantifies the amount of RKHS norm that remains available to the unknown component of the function.

Importantly, under the stated assumptions this bound is not merely an arbitrary conservative estimate. It is the exact worst-case pointwise error over the admissible RKHS class:

$$\sup\nolimits_{f \in \mathcal{G}_{\text{RKHS}}} | f(x) - g_n(x) | = P_n(x) \sqrt{R^2 - \| g_n \|_{\mathcal{H}_k}^2}.$$

To see this, let $r_x = k(\cdot, x) - \Pi_{V_n} k(\cdot, x)$. Then $r_x \perp V_n$ and $\| r_x \|_{\mathcal{H}_k} = P_n(x)$. The residual function $f - g_n$ must also be orthogonal to $V_n$, and its norm is bounded by $\sqrt{R^2 - \| g_n \|_{\mathcal{H}_k}^2}$.

### 4.3.5 Case of noisy data

The sharp certificate derived in the previous section assumes exact interpolation; the surrogate matches the data exactly at the training points. In practice, however, data are often noisy, and many common surrogates (such as regularized kernel estimators, GP, and standard Kriging predictors) do not interpolate the observations exactly. The sharp power-function certificate cannot be applied directly in these cases.

This section develops a general, valid but looser certificate that applies to any surrogate with known norm bounds. Suppose we have a surrogate $g_n \in \mathcal{H}_k$ that is not the minimum-norm interpolant. Assume we know:

$$\| g^* \|_{\mathcal{H}_k} \leq R, \quad \| g_n \|_{\mathcal{H}_k} \leq R_n.$$

Then a general certificate follows:

$$| g^*(x) - g_n(x) | \leq (R + R_n) \sqrt{k(x, x)}.$$

If $R_n \leq R$, this simplifies to $| g^*(x) - g_n(x) | \leq 2R \sqrt{k(x, x)}$.

This bound is valid but generally much looser than the sharp power-function certificate. It does not exploit the fact that the surrogate interpolates the data exactly. It should be clarified that we can not claim $2RP_n(x)$ as a general deterministic error bound for noisy or regularized predictors.

### 4.3.6 Relationship with Gaussian processes

RKHS interpolation is closely related to Gaussian process (GP) regression, but the deterministic and Bayesian interpretations must be kept distinct.

Consider a zero-mean GP $g \sim \mathcal{GP}(0, k)$ with fixed kernel hyperparameters and noiseless observations $g(x_i) = y_i$. Its posterior mean is [5]

$$m_n(x) = \boldsymbol{k}_n(x)^T K^{-1} y,$$

which is exactly the minimum-RKHS-norm kernel interpolant, $m_n = g_n$. Its posterior variance is

$$s_n^2(x) = k(x, x) - \boldsymbol{k}_n(x)^T K^{-1} \boldsymbol{k}_n(x),$$

which equals the squared RKHS power function; hence $s_n(x) = P_n(x)$ in this setting.

The interpretations differ. The GP posterior standard deviation is an uncertainty measure under a probabilistic model, whereas the power function is a geometric quantity that becomes part of a deterministic error certificate only if the additional assumptions

$$g^* \in \mathcal{H}_k, \quad | g^* |_{\mathcal{H}_k} \leq R$$

are independently justified. Under these assumptions, the RKHS projection argument gives the certificate

$$B_{\mathrm{RKHS}}(x) = s_n(x) \sqrt{R^2 - | g_n |_{\mathcal{H}_k}^2}.$$

The norm factor converts the power function into a worst-case deterministic error bound. The interpolation identity assumes $K$ is nonsingular (for example, distinct observation sites with a strictly positive-definite kernel), and the certificate requires $R^2 \geq | g_n |_{\mathcal{H}_k}^2$, as implied by consistency of the observations with the assumed norm bound.

For observations contaminated by independent Gaussian noise of variance $\sigma_\epsilon^2$, the posterior mean and variance instead involve $(K + \sigma_\epsilon^2 I)^{-1}$; the posterior mean is no longer an exact interpolant, and the preceding projection argument does not directly yield the same certificate. The same distinction applies to regularized kernel regression and Kriging implementations using a nonzero nugget. In short, the Bayesian posterior is not itself a certificate; it becomes one only when RKHS membership and the norm bound are supplied independently.

### 4.3.7 Kernel selection and epistemic level

The kernel and its hyperparameters are part of the definition of the admissible function class. Choosing $k = k_\theta$ therefore affects both the RKHS itself and the associated norm.

For a Level-T certificate, the kernel, its parameters, the RKHS membership assumption, and the norm bound $R$ must all be justified from theoretical or first-principles information.

For a Level-V certificate, these ingredients may be supported by deterministic numerical verification. For a Level-C certificate, conservative engineering assumptions may be used, provided that they are explicitly stated as assumptions defining the admissible class. If kernel parameters or $R$ are estimated statistically, statistical estimation alone does not establish a deterministic structural certificate. The uncertainty associated with those quantities must either be incorporated into the admissible class or treated through a separate statistical certification framework.

### 4.3.8 Practical implementation

For practical use within the ECB framework, the procedure is:

1. Define the admissible class. Select a kernel $k$ and justify the assumption $g^* \in \mathcal{H}_k$. If independent theoretical or engineering analysis establishes that the true response belongs to the selected RKHS, then the membership assumption can be used as part of a deterministic certificate. Merely selecting a kernel whose qualitative smoothness appears consistent with the response does not establish RKHS membership.
2. Establish the norm bound. Determine a deterministic or appropriately qualified bound $\| g^* \|_{\mathcal{H}_k} \leq R$.
3. Collect exact evaluations. Obtain $y_i = g^*(x_i)$ for $i = 1, \ldots, n$. If numerical discretization or measurement errors are present, they must be incorporated explicitly into the admissible class.
4. Construct the minimum-norm interpolant. Solve $K\alpha = y$, followed by $g_n(x) = \boldsymbol{k}_n(x)^T \alpha$.
5. Compute the power function. $P_n(x) = [k(x,x) - \boldsymbol{k}_n(x)^T K^{-1} \boldsymbol{k}_n(x)]^{1/2}$.
6. Compute the remaining norm budget. $R_{\text{rem}} = [R^2 - \alpha^T K \alpha]^{1/2}$.
7. Construct the pointwise certificate. $B_{\text{RKHS}}(x) = P_n(x) R_{\text{rem}}$.
8. Propagate to reliability. $P_c = \mathbb{P}[g_n(X) \leq -B_{\text{RKHS}}(X)]$, $M_{\mathcal{A}} = \mathbb{P}[| g_n(X) | \leq B_{\text{RKHS}}(X)]$.

Therefore, $P_f \in [P_c,\ P_c + M_{\mathcal{A}}]$.

**Remark 4.2.** The equality $P_n(x) = s_n(x)$ between the RKHS power function and GP posterior standard deviation holds in the noiseless interpolation setting with a zero-mean GP and fixed kernel parameters. This equality is a mathematical correspondence between the two formulations; it does not make the GP posterior standard deviation a deterministic error bound.

The deterministic certificate requires the additional admissible-class assumption

$$g^* \in \mathcal{H}_k, \ \ \| g^* \|_{\mathcal{H}_k} \leq R.$$

Consequently, a standard GP posterior variance should not be inserted directly into the certified reliability framework as $B(x)$ unless an appropriate deterministic error argument is supplied.

## 4.4 FEM-based surrogate

When the performance function is derived from the numerical solution of a partial differential equation, a posteriori error estimation in the finite-element method can provide a mechanism for constructing a structural certificate. The key point is that an FEM error estimator bounds the error in the computed state, whereas the ECB framework requires a bound on the error in the performance function. The two are connected through a certified bound for the quantity of interest.

In the ECB framework, the FEM approximation $g_h(x)$ serves as a surrogate for the true performance function. The FEM problem is solved once for each parameter value of interest (or for a set of training points), yielding a cheap-to-evaluate surrogate that can be used for large-scale Monte Carlo estimation. For example, if the problem is linear and the boundary conditions are homogeneous, the solution scales with the load magnitude, so a single FEM solve suffices for all Monte Carlo samples. In general, the FEM solve is performed for each training point, and the resulting surrogate is evaluated at all Monte Carlo samples without additional FEM solves. The certificate $B(x)$ is computed from the same FEM solution and inherits the same scaling or interpolation properties.

Consider a parameterized boundary-value problem $\mathcal{L}_x u(x) = f_x$ with exact solution $u(x)$ and finite-element approximation $u_h(x)$, where $x \in \mathcal{X}$ denotes the uncertain input. Suppose a reliable a posteriori estimator satisfies [6], [7]:

$$\| u(x) - u_h(x) \|_E \leq C_{\text{rel}}(x) \eta_h(x),$$

where $\|\cdot\|_E$ is the relevant energy norm, $\eta_h(x)$ is a computable residual estimator, and $C_{\mathrm{rel}}(x)$ is a reliability constant. Such residual-based a posteriori estimates are classical in finite-element analysis [43].

Let the exact and FEM-based performance functions be $g^*(x) = G(u,(x)x)$, and $g_h(x) = G(u_h,(x)x)$. Assume that the quantity of interest $G$ is Lipschitz continuous with respect to the energy norm$| G(u,x) - G(v,x) | \leq C_Q(x) \| u - v \|_E$.

Then $| g^*(x) - g_h(x) | \leq C_Q(x) C_{\mathrm{rel}}(x) \eta_h(x)$. Consequently, an admissible structural certificate is:

$$B(x) = C_Q(x) C_{\mathrm{rel}}(x) \eta_h(x).$$

Thus the FEM approximation together with its certified a posteriori error estimator defines an admissible class:

$$\mathcal{G}_{\mathrm{FEM}} = \{g : | g(x) - g_h(x) | \leq B(x) \ \forall x \in \mathcal{X}\}.$$

If the limit state depends on a pointwise value of the solution, for example $G(u) = u(x_0)$, the energy-norm estimate must be transferred, directly or indirectly, to the pointwise quantity of interest. In one spatial dimension, the Sobolev embedding $H^1(0,L) \hookrightarrow C^0([0,L])$ gives $\| u - u_h \|_{L^\infty(0,L)} \leq C_{\mathrm{emb}} \| u - u_h \|_{H^1(0,L)}$. If the energy norm controls the $H^1$ norm, $\| v \|_{H^1(0,L)} \leq C_E \| v \|_E$, then:

$$| u(x_0) - u_h(x_0) | \leq C_{\mathrm{emb}} C_E C_{\mathrm{rel}} \eta_h.$$

Hence a valid pointwise certificate is:

$$B(x) = C_{\mathrm{emb}} C_E C_{\mathrm{rel}} \eta_h(x).$$

The constants must themselves be justified over the admissible parameter domain $\mathcal{X}$. In higher spatial dimensions ($d \geq 2$), an energy-norm estimate alone generally does not provide a pointwise bound because $H^1(\Omega) \hookrightarrow / L^\infty(\Omega)$. Specialized pointwise, $L^\infty$, duality-based, or quantity-of-interest error estimates may be required [7], [43].

The epistemic level of the resulting certificate follows the weakest-link principle (see Section 2). If the reliability constant, quantity-of-interest bound, residual estimator, and parameter-domain assumptions are all mathematically established, the certificate can attain Level T. If one or more components rely on validated numerical verification, the certificate is classified at Level V. If a component is introduced through a conservative engineering assumption, the certificate is limited to Level C.

## 4.5 Physics-informed surrogates as certified approximations

Physics-informed machine-learning (PIML) models [44] (e.g., physics-informed neural networks (PINNs) [45]) can be treated within the ECB framework as computable surrogates of a known governing model. Their physics-informed training does not, by itself, provide a certificate; certification follows only when the surrogate error is bounded by a deterministic residual-to-error estimate.

Let the exact state $u$ satisfy:

$$\mathcal{L}u = f \text{ in } \Omega, \ \mathcal{B}u = b \text{ on } \partial\Omega$$

and let $\tilde{u}_\theta$ be a PIML approximation. Define the interior residual and boundary defects by:

$$r_\theta = f - \mathcal{L}\tilde{u}_\theta, \ d_\theta = b - \mathcal{B}\tilde{u}_\theta$$

Suppose the governing problem admits a stability estimate:

$$\| u - \tilde{u}_\theta \|_{\mathcal{Z}} \leq C_{\mathrm{stab}} \left( \| r_\theta \|_{\mathcal{X}} + \| d_\theta \|_{\mathcal{Y}} \right)$$

Then:

$$B_u(\theta) = C_{\text{stab}}\left(\| r_\theta \|_{\mathcal{X}} + \| d_\theta \|_{\mathcal{Y}}\right)$$

is an admissible deterministic certificate:

$$\| u - \tilde{u}_\theta \|_{\mathcal{Z}} \leq B_u(\theta)$$

Thus, the certification mechanism is not the PIML architecture or training loss itself, but the combination of (i) a rigorously and deterministically bounded residual, (ii) all relevant boundary-condition defects, and (iii) a mathematically justified stability constant. Evaluating $r_\theta$ at a finite collocation grid is not itself a deterministic bound on $\| r_\theta \|_{\mathcal{X}}$; a small residual at sampled points does not preclude a large residual between them. A valid certificate requires a rigorous enclosure of the residual over the full domain (for example, a Lipschitz bound relating grid values to the continuum supremum, interval arithmetic, or another validated numerical technique), not the sampled values alone.

The epistemic level of a PIML certificate is determined by the justification of the stability estimate and residual bounds.

## 4.6. System-identified physics models

System identification [46], [47] provides a certification pathway for models inferred or calibrated from experimental data. Within the ECB framework, certification depends not on the origin of the model, but on whether the identification procedure supplies defensible bounds on model parameters and model-form discrepancy.

Let the identified model be $g_{\text{model}}(x;\theta),\ \theta \in \Theta$, where $\Theta$ is a compact admissible parameter set, and represent the true performance function as $g^*(x) = g_{\text{model}}(x;\theta^*) + \delta(x),\ \theta^* \in \Theta$, where $\delta$ denotes the remaining model-form discrepancy. Suppose the identification and validation procedure provides a defensible deterministic bound $| \delta(x) | \leq \Delta,\ x \in \Omega$. The corresponding admissible class is

$$\mathcal{G}_{\text{sysID}} = \{g_{\text{model}}(x;\theta) + \delta(x) : \theta \in \Theta, | \delta(x) | \leq \Delta, x \in \Omega\}.$$

Let $g_n$ be the computable model used for reliability evaluation, for example

$$g_n(x) = g_{\text{model}}\left(x;\hat{\theta}\right),\ \hat{\theta} \in \Theta.$$

For every $g \in \mathcal{G}_{\text{sysID}}$,

$$| g(x) - g_n(x) | \leq | g_{\text{model}}(x;\theta) - g_n(x) | + | \delta(x) | \leq \text{sup}_{\vartheta \in \Theta} | g_{\text{model}}(x;\vartheta) - g_n(x) | + \Delta.$$

Hence the structural certificate is $B_{\text{sysID}}(x) = \sup\limits_{\theta \in \Theta} | g_{\text{model}}(x;\theta) - g_n(x) | + \Delta,\ x \in \Omega$. Thus,

$$| g^*(x) - g_n(x) | \leq B_{\text{sysID}}(x),\ x \in \Omega.$$

The discrepancy bound is certified only on the validation domain $\Omega$. If reliability is evaluated over a larger input space, the probability mass outside $\Omega$ is uncertified and must be included explicitly:

$$P_f \in \left[P_c^\Omega,\ P_c^\Omega + M_{\mathcal{A}}^\Omega + P(X \notin \Omega)\right].$$

If the discrepancy bound is valid over the entire relevant domain, the final term vanishes.

Finally, the certificate inherits the weakest justification among the knowledge components. Thus, system identification is neither intrinsically weaker nor stronger than analytical modeling: the decisive criterion is whether the resulting admissible class is defensible and the resulting bound is mathematically valid.

## 4.7 Optimization-based certification

When the admissible epistemic class is parameterized, certificate construction may be formulated as a rigorous optimization problem. For parametric classes $g(x;\theta)$, the smallest pointwise structural certificate is

$$B(x) = \sup_{\theta \in \Theta} \mid g(x; \theta) - g_n(x) \mid.$$

This is a global optimization problem. For general nonconvex optimization, globally tight optimization can be computationally intractable; in broad problem classes, global optimization is NP-hard. However, for problems with special structure—convexity, monotonicity, known Lipschitz constants, or polynomial forms—certified global optimization, convex duality, interval branch-and-bound, or sum-of-squares (SOS) [48], [49], [50] methods can provide rigorous upper bounds on this supremum. The applicability of each method is limited: convex duality requires convexity; interval branch-and-bound may be slow in high dimensions; SOS requires $g(x; \theta)$ to be polynomial in $\theta$. Standard SOS formulations require polynomial constraints/objectives [50] and therefore do not directly apply to general non-polynomial surrogates; specialized reformulations or other global optimization methods may be required for neural-network models.

Once a valid $B(x)$ is obtained—the computational efficiency of this step is not the focus here—the Certificate Transfer Principle yields the certified failure-probability interval $P_f \in [P_c,\ P_c + M_{\mathcal{A}}]$. However, the usefulness of this interval depends on the magnitude of $B(x)$. If $B(x)$ is large—so large that $g_n(x) + B(x) > 0$ almost everywhere and $g_n(x) - B(x) < 0$ almost everywhere—the interval collapses to $[0, 1]$, which is uninformative. The optimization certificate is mathematically valid but practically useless. The practitioner must assess whether the computed $B(x)$ yields a meaningful interval.

Therefore, the practitioner must consider three factors when using optimization-based certification: (i) Does the problem have sufficient structure (convexity, polynomial form, moderate dimension, etc.) to make global optimization tractable? (ii) Is the admissible class $\mathcal{G}$ justified independently (epistemic certificate)? (iii) Does the computed $B(x)$ yield a meaningful interval? If any answer is negative, optimization-based certification is either infeasible, invalid, or uninformative. The ECB framework does not require optimization-based certification; it is one of several pathways for constructing $B(x)$, appropriate only when the problem structure and available justification warrant it.

## 4.8 Data-driven surrogates

When no structural knowledge is available, conformal prediction and scenario optimization provide a valid probabilistic guarantee [29], [31], [51]. The certificate is constant over the input space, which means it may be conservative, but it is honest. This case was developed in detail in Section 3 and Part I, [34], and is named here for completeness.

# 5. Numerical example

Unlike the conventional empirical paradigm, in which a method is developed and its effectiveness is subsequently assessed through numerical examples and benchmark problems, the certified reliability framework presented in Parts I and II is grounded in proven mathematical results. The ambiguity decomposition, the certified interval, the minimax optimality results, and the information monotonicity theorem are established analytically and do not depend on numerical validation. This illustrative example therefore does not serve to prove the theory. Its purpose is to demonstrate the implementation of the ECB framework across different certification pathways, verify the correct construction and evaluation of the resulting certificates, and show how the theoretical guarantees translate into practical computations. In particular, the example demonstrate how engineering knowledge is converted into error certificates and how those certificates, in turn, produce guaranteed intervals containing the true failure probability.

To illustrate the theoretical developments of Part I and demonstrate the practical implementation of the ECB framework from Part II, we present a comprehensive numerical study on a 1D axial bar problem [52]. The problem is chosen because it admits an exact analytical solution, enabling rigorous verification of all certified intervals against the true failure probability. The engineering problem remains identical across all scenarios; only the available justified knowledge changes. This embodies the Information Transparency Principle—the central tenet of the ECB framework. A complete step-by-step description of each scenario—including all intermediate calculations, certificate constructions, and evaluation steps—is provided in the Supplementary Material.

## 5.1. The physical problem

Consider the 1D axial bar problem [52]:

$$-(EA(x)u')' = q(x), \; x \in (0, L),$$

with boundary conditions:

$$u(0) = 0, \; EA(L)u'(L) = 0.$$

The cross-sectional area and load vary linearly:

$$A(x) = A_0(1 + \alpha x), \; q(x) = q_0(1 + \beta x).$$

The quantity of interest is the tip displacement $u(L)$. The performance function is defined as failure when this displacement exceeds a safety threshold:

$$g(X) = u_{\text{lim}} - u(L; X),$$

where $X = (q_0, E, A_0)$ are lognormally distributed random variables representing load amplitude, Young's modulus, and cross-sectional area at the root, respectively.

## 5.2. Input random variables

For a lognormal variable with mean $\mu$ and coefficient of variation $\nu$, the natural parameters are:

$$\zeta^2 = \ln(1 + \nu^2), \; \lambda = \ln(\mu) - \frac{\zeta^2}{2}.$$

All dimensional quantities are converted to consistent SI units before evaluating these parameters. For the numerical study, we set $L = 1\,m$, $\alpha = 0.5$, and $\beta = 0.3$. The random variables are summarized in Table 5.

Table 5. Random variables for the 1D bar problem

| Variable | Description | Distribution | Mean | COV | $\zeta$ | $\lambda$ |
| --- | --- | --- | --- | --- | --- | --- |
| $q_0$ | Load amplitude | Lognormal | 10 kN/m | 0.20 | 0.1980 | 2.2830 |
| $E$ | Young's modulus | Lognormal | 200 GPa | 0.05 | 0.0500 | 26.0203 |
| $A_0$ | Cross-sectional area at root | Lognormal | 0.01 $m^2$ | 0.03 | 0.0300 | -4.6056 |

## 5.3 Certified reliability results

As a reference scenario, we assume that the practitioner has complete knowledge of the system: the mathematical solution of the governing PDE is known in closed form. This is the ideal case where there is no approximation error at all. The performance function is known exactly:

$$g^*(X) = u_{\text{lim}} - \frac{q_0}{EA_0} F_{\text{scale}}$$

The admissible class contains exactly one function $\mathcal{G}_{\text{exact}} = \{g^*\}$. The surrogate is exact $g_n(x) = g^*(x) \; \forall x$ and the certificate is identically zero $B(x) \equiv 0$ with $M_{\mathcal{A}} = 0$. The certified interval collapses to a point $P_f \in [1.00 \times 10^{-3}, \; 1.00 \times 10^{-3}]$. The epistemic level is T because the solution is proven mathematically. This is the limiting case of the certified framework: perfect knowledge yields zero epistemic uncertainty.

Table 6 shows the summary of results with certified intervals, ambiguity masses, and epistemic levels for different certification scenario. Each row corresponds to one certification pathway of Part II; the required steps under each scenario are given in the supplementary material. Every deterministic certified interval contains the true failure probability $P_f = 1.00 \times 10^{-3}$.

Results reveals that interval width is not ordered by level. PIML (Level V) and conformal PCE (Level S) give the tightest intervals; certified FEM (Level T) is wider; conformal RKHS (Level S) is far the widest. The same physical problem yields different certified intervals depending on the available knowledge and the chosen certification mechanism, and every interval contains the true $P_f$. The ambiguity masses quantify what the evidence leaves unresolved; the levels state what the evidence rests on. The framework thus makes the epistemic status of a reliability analysis explicit rather than implicit.

Table 6. Summary of Certification Scenarios

| Scenario | Epistemic Level | $M_{\mathcal{A}}$ | Certified Interval |
| --- | --- | --- | --- |
| Exact | T | 0 | $[1.00 \times 10^{-3},\ 1.00 \times 10^{-3}]$ |
| FEM ($N_e$ *=16384) | T | $7.31 \times 10^{-4}$ | $[7.11 \times 10^{-4},\ 1.44 \times 10^{-3}]$ |
| Certified-SORM | T | $1.67 \times 10^{-3}$ | $[8.48 \times 10^{-4},\ 2.516 \times 10^{-3}]$ |
| RKHS Gaussian | C | $1.084 \times 10^{-3}$ | $[0,\ 1.084 \times 10^{-3}]$ |
| RKHS Matérn 5/2 | C | $1.732 \times 10^{-3}$ | $[0,\ 1.732 \times 10^{-3}]$ |
| RKHS Matérn 3/2 | C | $1.750 \times 10^{-3}$ | $[0,\ 1.750 \times 10^{-3}]$ |
| Conformal PCE | S | $1.05 \times 10^{-4}$ | 80% inclusion of $P_f$ in the bound. |
| Conformal RKHS | S | 0.132 | 100% inclusion of $P_f$ in the bound. |
| PIML | V | $1.04 \times 10^{-4}$ | $[9.28 \times 10^{-4},\ 1.032 \times 10^{-3}]$ |

* $N_e$: Numebr of elements

## 6. Conclusions

Building on Part I, this paper has developed the Epistemic Class Builder (ECB) as a practical framework for translating engineering knowledge into explicit, verifiable, and auditable reliability guarantees. Its central construction proceeds from knowledge to an admissible class, from the class to a certificate, and from the certificate to a reliability bound $P_f \in [P_c,\ P_c + M_{\mathcal{A}}]$, in which unresolved uncertainty is made explicit and structural certification of model discrepancy is kept distinct from statistical certification of sampling uncertainty. We have established a library of certified surrogates unified by six generalized certification mechanisms—approximation-based, residual/stability-based, monotonicity/order-based, energy-based, scenario-based, and conformal (opening a new door for future development: any mechanism or surrogate with a justified error bound can be integrated into the framework without redesigning the theory). Each analysis produces a documented, auditable knowledge state that persists, can be inherited, and can be refined—making reliability analysis cumulative rather than disposable.

This theory redefines the engineer's role: from selecting methods and tuning parameters to curating evidence. The certificate $B(x)$ documents everything known about the physical system—physical laws, numerical verification, and empirical validation—into a verifiable bound on model discrepancy. It also redefines model selection: models are evaluated by their ability to reduce ambiguity mass and strengthen the guarantee, not merely by predictive accuracy. Anchor-based refinement shows how performance-function evaluations constrain the admissible class and reduce ambiguity, including under adaptive sampling; but finite evaluations alone cannot establish behaviour in unexplored regions, because reducing ambiguity there requires independently justified mechanisms for propagating information between evaluation points. Sampling determines where information is acquired; certification determines what can validly be concluded from it.

## 6. References

[1] M. Rashki, “Certified Structural Reliability Theory— Part I: Mathematical Foundation,” *Structural Safety (under review)*, 2026.

[2] A. Berlinet and C. Thomas-Agnan, *Reproducing kernel Hilbert spaces in probability and statistics*. Kluwer Academic Publishers, 2004.

[3] J. H. Manton and P.-O. Amblard, “A Primer on Reproducing Kernel Hilbert Spaces,” *Found. Trends Signal Process.*, vol. 8, no. 1–2, pp. 1–126, Dec. 2015, doi: 10.1561/2000000050.

[4] K. Muandet, K. Fukumizu, B. Sriperumbudur, and B. Schölkopf, “Kernel Mean Embedding of Distributions: A Review and Beyond,” *Found. Trends Mach. Learn.*, vol. 10, no. 1–2, pp. 1–141, Jun. 2017, doi: 10.1561/2200000060.

[5] C. E. Rasmussen, “Gaussian Processes in Machine Learning,” *Advanced Lectures on Machine Learning: ML Summer Schools 2003, Canberra, Australia, February 2 - 14, 2003, Tübingen, Germany, August 4 - 16, 2003, Revised Lectures*. Springer Berlin Heidelberg, Berlin, Heidelberg, pp. 63–71, 2004. [Online]. Available: https://doi.org/10.1007/978-3-540-28650-9_4

[6] M. Ainsworth and J. T. Oden, *A Posteriori Error Estimation in Finite Element Analysis*. John Wiley & Sons, Inc, 2000. doi: 10.1002/9781118032824.ch3.

[7] R. Verfürth, *A Posteriori Error Estimation Techniques for Finite Element Methods*. Oxford University Press, 2013. doi: 10.1093/acprof:oso/9780199679423.001.0001.

[8] F. Brezzi and M. Fortin, *Mixed and Hybrid Finite Element Methods*, 1st ed. Springer New York, NY, 2012. doi: https://doi.org/10.1007/978-1-4612-3172-1.

[9] C. Wieners, “D. Boffi, F. Brezzi, and M. Fortin: Mixed Finite Element Methods and Applications, Springer Series in Computational Mathematics, Vol. 44, Springer 2013,” *ZAMM - J. Appl. Math. Mech. Z. Angew. Math. Mech.*, vol. 94, no. 9, pp. 739–739, Sep. 2014, doi: 10.1002/zamm.201490021.

[10] P. Deuflhard, *Newton Methods for Nonlinear Problems*, 1st ed. Springer Berlin, Heidelberg, 2011. doi: https://doi.org/10.1007/978-3-642-23899-4.

[11] E. de Rocquigny, “Structural reliability under monotony: Properties of FORM, simulation or response surface methods and a new class of Monotonous Reliability Methods (MRM),” *Struct. Saf.*, vol. 31, no. 5, pp. 363–374, Sep. 2009, doi: 10.1016/j.strusafe.2009.02.002.

[12] N. Bousquet, “Accelerated Monte Carlo estimation of exceedance probabilities under monotonicity constraints,” *Ann. Fac. Sci. Toulouse Mathématiques*, vol. Ser. 6, 21, no. 3, pp. 557–591, 2012, doi: 10.5802/afst.1345.

[13] N. Bousquet, T. Klein, and V. Moutoussamy, “Approximation of Limit State Surfaces in Monotonic Monte Carlo Settings, with Applications to Classification,” *SIAMASA J. Uncertain. Quantif.*, vol. 6, no. 1, pp. 1–33, 2018, doi: 10.1137/15M1015091.

[14] J. N. Reddy, *Energy Principles and Variational Methods in Applied Mechanics*, 3rd ed. Wiley, 2017.

[15] W. PRAGER and J. L. SYNGE, “Approximations in elasticity based on the concept of function space,” *Q. Appl. Math.*, vol. 5, no. 3, pp. 241–269, 1947.

[16] F. Bertrand and D. Boffi, “The Prager-Synge theorem in reconstruction based a posteriori error estimation.” 2019. [Online]. Available: https://arxiv.org/abs/1907.00440

[17] J. M. Danskin, “The Theory of Max-Min, with Applications,” *SIAM J. Appl. Math.*, vol. 14, no. 4, pp. 641–664, 1966.

[18] I. Ekeland and R. Témam, *Convex Analysis and Variational Problems*. Society for Industrial and Applied Mathematics, 1999. doi: 10.1137/1.9781611971088.

[19] L. Mell, V. Rey, and F. Schoefs, “Support vectors machines for the estimation of probability of failure: Multifidelity classifiers built from a posteriori discretization error estimators,” *Struct. Saf.*, vol. 102, p. 102321, May 2023, doi: 10.1016/j.strusafe.2023.102321.

[20] M. C. Campi, G. Calafiore, and S. Garatti, “Interval predictor models: Identification and reliability,” *Automatica*, vol. 45, no. 2, pp. 382–392, Feb. 2009, doi: 10.1016/j.automatica.2008.09.004.

[21] Faes Matthias *et al.*, “On the Robust Estimation of Small Failure Probabilities for Strong Nonlinear Models,” *ASCE-ASME J. Risk Uncertain. Eng. Syst. Part B Mech. Eng.*, vol. 5, no. 4, p. 041007, Dec. 2019, doi: 10.1115/1.4044044.

[22] J. Sadeghi, M. de Angelis, and E. Patelli, “Robust propagation of probability boxes by interval predictor models,” *Struct. Saf.*, vol. 82, p. 101889, Jan. 2020, doi: 10.1016/j.strusafe.2019.101889.

[23] R. Rocchetta, Q. Gao, and M. Petkovic, “Soft-constrained interval predictor models and epistemic reliability intervals: A new tool for uncertainty quantification with limited experimental data,” *Mech. Syst. Signal Process.*, vol. 161, p. 107973, 2021, doi: https://doi.org/10.1016/j.ymssp.2021.107973.

[24] G. C. Calafiore and M. C. Campi, “The scenario approach to robust control design,” *IEEE T AUTOMAT CONTR*, vol. 51, no. 5, pp. 742–753, 2006.

[25] M. C. Campi and S. Garatti, “The Exact Feasibility of Randomized Solutions of Uncertain Convex Programs,” *SIAM J. Optim.*, vol. 19, no. 3, pp. 1211–1230, 2008, doi: 10.1137/07069821X.

[26] M. C. Campi and S. Garatti, “Wait-and-judge scenario optimization,” *Math. Program.*, vol. 167, no. 1, pp. 155–189, Jan. 2018, doi: 10.1007/s10107-016-1056-9.

[27] S. Garatti and M. C. Campi, “Non-convex scenario optimization,” *Math. Program.*, vol. 209, no. 1, pp. 557–608, Jan. 2025, doi: 10.1007/s10107-024-02074-3.

[28] S. Garatti and M. C. Campi, “Risk and complexity in scenario optimization,” *Math. Program.*, vol. 191, no. 1, pp. 243–279, Jan. 2022, doi: 10.1007/s10107-019-01446-4.

[29] V. Vovk, A. Gammerman, and G. Shafer, “Algorithmic Learning in a Random World,” in *Algorithmic Learning in a Random World*, 2005. doi: 10.1007/b106715.

[30] V. Vovk, “Conditional Validity of Inductive Conformal Predictors,” presented at the Proceedings of the Asian Conference on Machine Learning, PMLR, 2012, pp. 475–490. [Online]. Available: https://proceedings.mlr.press/v25/vovk12.html

[31] G. Shafer and V. Vovk, “A Tutorial on Conformal Prediction,” *J Mach Learn Res*, vol. 9, pp. 371–421, Jun. 2008.

[32] C. J. Clopper and E. S. Pearson, “The Use of Confidence or Fiducial Limits Illustrated in the Case of the Binomial,” *Biometrika*, vol. 26, no. 4, pp. 404–413, 1934, doi: 10.2307/2331986.

[33] E. Jaber, V. Chabridon, and M. Mougeot, “AK-MCS-C2: Active Kriging Monte Carlo Simulation Method with Conformal Certification for Failure Probability Estimation,” Jun. 2026, [Online]. Available: https://arxiv.org/abs/2606.20191

[34] M. Rashki and M. G. R. Faes, “Conformal Probability Bounds for Surrogate-Based Reliability Analysis,” *Under review (Structural Safety)*, 2026.

[35] A. Hatstatt, X. Zhu, and B. Sudret, “Conformal prediction for full and sparse polynomial chaos expansions,” Jan. 23, 2026, *arXiv*: arXiv:2601.16636. doi: 10.48550/arXiv.2601.16636.

[36] O. C. Pasche, H. Lam, and S. Engelke, “Extreme Conformal Prediction: Reliable Intervals for High-Impact Events,” arXiv.org. Accessed: Apr. 07, 2026. [Online]. Available: https://arxiv.org/abs/2505.08578v3

[37] V. Gopakumar *et al.*, “Uncertainty quantification of surrogate models using conformal prediction,” *Mach. Learn. Sci. Technol.*, vol. 7, no. 1, p. 015025, Feb. 2026, doi: 10.1088/2632-2153/ae2e7b.

[38] K. Breitung, “The geometry of limit state function graphs and subset simulation: Counterexamples,” *Reliab. Eng. Syst. Saf.*, vol. 182, pp. 98–106, Feb. 2019, doi: 10.1016/j.ress.2018.10.008.

[39] M. Rashki, “SESC: A new subset simulation method for rare-events estimation,” *Mech. Syst. Signal Process.*, vol. 150, p. 107139, Mar. 2021, doi: 10.1016/j.ymssp.2020.107139.

[40] M. Rashki, “Hybrid control variates-based simulation method for structural reliability analysis of some problems with low failure probability,” *Appl. Math. Model.*, vol. 60, pp. 220–234, Aug. 2018, doi: 10.1016/j.apm.2018.03.009.

[41] B. Sudret, “Global sensitivity analysis using polynomial chaos expansions,” *Bayesian Netw. Dependability*, vol. 93, no. 7, pp. 964–979, Jul. 2008, doi: 10.1016/j.ress.2007.04.002.

[42] H. Wendland, “Piecewise polynomial, positive definite and compactly supported radial functions of minimal degree,” *Adv. Comput. Math.*, vol. 4, no. 1, pp. 389–396, Dec. 1995, doi: 10.1007/BF02123482.

[43] I. Babuška and W. C. Rheinboldt, “A-posteriori error estimates for the finite element method,” *Int. J. Numer. Methods Eng.*, vol. 12, no. 10, pp. 1597–1615, 1978, doi: 10.1002/nme.1620121010.

[44] G. E. Karniadakis, I. G. Kevrekidis, L. Lu, P. Perdikaris, S. Wang, and L. Yang, “Physics-informed machine learning,” *Nat. Rev. Phys.*, vol. 3, no. 6, pp. 422–440, Jun. 2021, doi: 10.1038/s42254-021-00314-5.

[45] M. Raissi, P. Perdikaris, and G. E. Karniadakis, “Physics-informed neural networks: A deep learning framework for solving forward and inverse problems involving nonlinear partial differential equations,” *J. Comput. Phys.*, vol. 378, pp. 686–707, Feb. 2019, doi: 10.1016/j.jcp.2018.10.045.

[46] F. Kozin and H. G. Natke, “System identification techniques,” *Struct. Saf.*, vol. 3, no. 3, pp. 269–316, Aug. 1986, doi: 10.1016/0167-4730(86)90006-8.

[47] K. J. Keesman, *System Identification: An Introduction*. Springer London, 2011.

[48] M. Gencsi and B. G.-Tóth, “Efficient use of optimality conditions in Interval Branch and Bound methods,” *EURO J. Comput. Optim.*, vol. 13, p. 100108, Jan. 2025, doi: 10.1016/j.ejco.2025.100108.

[49] S. Boyd and L. Vandenberghe, *Convex Optimization*. Cambridge University Press, 2004.

[50] J. B. Lasserre, “Global Optimization with Polynomials and the Problem of Moments,” *SIAM J. Optim.*, vol. 11, no. 3, pp. 796–817, Jan. 2001, doi: 10.1137/S1052623400366802.

[51] R. F. Barber, E. J. Candès, A. Ramdas, and R. J. Tibshirani, “Conformal prediction beyond exchangeability,” *Ann. Stat.*, vol. 51, no. 2, pp. 816–845, Apr. 2023, doi: 10.1214/23-AOS2276.

[52] A. Tabarraei, “Bayesian sequential quantum amplitude estimation for rare-event structural failure probability,” *Reliab. Eng. Syst. Saf.*, vol. 281, p. 113922, May 2027, doi: 10.1016/j.ress.2026.113922.